\documentclass[11pt,a4paper]{article} %{report} %

\usepackage{natbib}
\usepackage{multirow}
\usepackage{stmaryrd}
\usepackage{graphicx}
\usepackage{caption}
\usepackage{subcaption}
\usepackage{bbm}
\usepackage{bm}
\usepackage{verbatim}
\usepackage{enumerate}
\usepackage[hyperindex]{hyperref}
\usepackage{amsmath, amssymb, amsthm, amscd}
\usepackage{fancybox}
\usepackage{xcolor}
\usepackage{fix-cm}
\usepackage{booktabs}
\usepackage{multirow}
\usepackage[T1]{fontenc}
\usepackage[ruled,vlined]{algorithm2e}
\newlength{\querylen}
\theoremstyle{plain}
\newtheorem{defi}{Definition}
\newtheorem{rmk}{Remark}

\newtheorem{?}{Question}

\usepackage{enumitem}

\newcommand{\1}{\mathbbm{1}}

\usepackage{color}

\makeatletter
\renewcommand\subsection{\@startsection{subsection}{2}{\z@}%
	{-3.25ex\@plus -1ex \@minus -.2ex}%
	{1.5ex \@plus .2ex}%  % changed: remove minus sign
	{\normalfont\normalsize\bfseries}}

\renewcommand\subsubsection{\@startsection{subsubsection}{3}{\z@}%
	{-3.25ex\@plus -1ex \@minus -.2ex}%
	{1.5ex \@plus .2ex}%  % changed: remove minus sign
	{\normalfont\normalsize\bfseries}}
\makeatother

\usepackage{setspace}
\usepackage[titles]{tocloft}

\DeclareRobustCommand{\indicator}{%
  \mathord{\text{\normalfont\fontencoding{U}\fontfamily{bbm}\selectfont 1}}%
}

\begin{document}
\title{Bayesian Change-Point Detection in Dynamic Gaussian Graphical Models via Joint Graph-Duration Modeling}
\author{Erdong Guo\thanks{Department of Statistical Science, University College London, Email: %\href{mailto:erdong.guo.22@ucl.ac.uk}%{\texttt{erdong.guo.22@ucl.ac.uk}}},
erdong.guo.22@ucl.ac.uk}, 
Alexandros Beskos\thanks{Department of Statistical Science, University College London}, and Maria De Iorio\thanks{Yong Loo Lin School of Medicine, National University of Singapore}}
\date{}	
\maketitle
\begin{abstract}
	Detecting structural changes in evolving conditional dependence networks requires joint inference on change-point locations and graph structures, 
	while accounting for uncertainty 
	in all unobserved model components.
	%in the temporal segmentation. 
	We develop a tailored %particle-based 
       Markov chain Monte Carlo (MCMC) framework for Bayesian change-point inference in a class of dynamic Gaussian graphical models (DGGMs). 
	The method incorporates the graph and its integer-valued duration into a %unified
	unified state that gives rise to a Feynman-Kac model, 
	%state, 
	thus enabling their joint propagation within a particle system. 
	To facilitate exploration of competing posterior configurations, we introduce tempered `mutation' moves that %jointly 
	update both change points and graph structures or perturb graphs while preserving the segmentation, 
	together with a Metropolis-Hastings mechanism for locally relocating change points without changing their number. 
	%   The unified HMM formulation supports sequential inference while explicitly incorporating change-point waiting times through the duration component of the latent state. 
	Compared with previous approaches that combine an outer reversible-jump MCMC scheme for change-point configurations with an inner particle filter for graph sequences, our approach provides a more integrated approach to joint graph and change-point inference, with dedicated moves for exploring and refining  segmentation states. 
	Simulation studies across graph dimensions from $5$ to $20$ nodes demonstrate accurate identification of known change points and provide complementary diagnostics of posterior exploration and graph evolution. 
	We apply the method to weekly log returns of nine U.S.~industry portfolios from January 2019 to December 2021. 
	The inferred change-point probabilities show strong support for transitions at certain time points, broadly agreeing with previous %Bayesian and frequentist 
	analyses, while configuration-level posterior summaries quantify uncertainty for alternative segmentations. 
	These results illustrate the potential of the proposed framework for joint Bayesian inference on temporal segmentation and evolving dependence structures.
\end{abstract}

\section{Introduction}
Graphical models provide a principled framework for characterising the conditional dependence structure of multivariate stochastic systems~\citep{lauritzen1996graphical}. 
%with the graph encoding conditional independence relationships among variables~\citep{lauritzen1996graphical}. 
In many applications, however, these relationships evolve over time, 
potentially exhibiting abrupt structural transitions that cannot be adequately represented by a single static graph~\citep{JMLR:v21:18-410, pmlr-v15-kolar11a, 10.1214/23-AOAS1801}. 
This motivates the development of dynamic Gaussian graphical models (DGGMs) with change points, 
in which the observation sequence is partitioned into an unknown number of temporal regimes, each governed by a distinct graph structure. 
Such models require the temporal segmentation and the evolution of the underlying dependence structure to be described jointly: the segmentation determines the observations that inform each regime-specific graph, 
while the inferred graphs provide evidence about the locations of structural transitions. 
In Gaussian graphical models (GGMs), conditional independence is encoded by the zero entries of the precision matrix, thus changes in graph structure correspond to alternations in the matrix sparsity pattern. 
Consequently, change-point detection is intrinsically linked to covariance selection, sparse precision-matrix estimation, and the recovery of a sequence of potentially distinct graphs~\citep{pmlr-v15-kolar11a, 10.1111/rssb.12033, JMLR:v19:17-218, JMLR:v22:20-327}. 

A central modelling choice in this context concerns the representation of the temporal evolution. Temporally regularised approaches encourage neighbouring graph structures or precision matrices to remain similar, allowing dependence to evolve over time~\citep{pmlr-v15-kolar11a, 10.1145/3097983.3098037}, 
whereas piecewise-stationary formulations explicitly represent abrupt transitions between regimes and seek to identify both the number and the locations of the change points. 
The latter setting is particularly challenging in high dimensions, as the number of possible graph edges grows quadratically with the number of variables, 
individual regimes may contain relatively few observations, and uncertainty in the segmentation affects the accuracy of graph estimation. 
Existing frequentist approaches %address these challenges through 
apply penalised likelihood, sparse regression, and
optimisation procedures, with theoretical guarantees for change-point estimation and graph recovery under  sparsity and regularity conditions~\citep{10.1111/rssb.12205, JMLR:v19:17-218, https://doi.org/10.1002/asmb.2373, JMLR:v22:20-327}. 
Related developments extend graph estimation to heavy-tailed observations and sequential monitoring, addressing robustness and online detection, respectively~\citep{https://doi.org/10.1002/asmb.2373, 3455716.3455798}. 

Bayesian formulations provide an important approach by assigning probabilistic structure to the unknown segmentation and graph sequence, 
thereby allowing quantification of uncertainty jointly, both for the change points and for the underlying graphs. Indicatively, \cite{10.1214/23-AOAS1801} develop a Bayesian multivariate stochastic volatility model in which a time-varying sequence of GGMs captures abrupt changes in conditional dependence, while the number and locations of change points and the graph structures are all treated as unknown quantities for posterior inference. 
%The formulation in \cite{10.1214/23-AOAS1801} also illustrates how a probabilistic model for structural changes can be coupled with a computationally tractable latent-state representation to facilitate inference in a high-dimensional parameter space. 
More broadly, these developments highlight a fundamental challenge in change-point modeling for DGGMs: temporal segmentation, graph sparsity, and regime-specific dependence cannot be inferred independently, since uncertainty in any one component propagates to the others. This motivates the development of  probabilistic formulations that explicitly represent the joint structure of the latent graph process and the change-point mechanism, together with computational methods capable of exploring the resulting complex posterior distribution.

From a computational perspective, Bayesian inference for change-point models presents substantial challenges given that the number and locations of change points are unknown, 
the associated parameter space may be trans-dimensional, and the latent states can exhibit strong posterior dependence. 
Sequential Monte Carlo (SMC) methods provide a natural framework for approximating evolving filtering distributions through weighted particle populations, 
while particle MCMC (PMCMC) methods combine SMC with MCMC to facilitate posterior inference in complex latent-variable models~\citep{doi:10.1049/ip-f-2.1993.0015, andrieu_pmcmc}. 
For change-point detection, \cite{chopin2007dynamic} developed a particle filtering and smoothing approach that accommodates an unknown number of structural changes, while  \citep{persing2015simulation} employed particle marginal Metropolis-Hastings to perform Bayesian inference in a trans-dimensional change-point model. 
Related developments in reversible-jump MCMC and annealed importance sampling provide further tools for exploring model spaces of varying dimensions \citep{karagiannis2013annealed}. Building on these methodological advances, \cite{10.1214/23-AOAS1801} developed a PMCMC framework for change-point detection in a class of DGGMs, treating the number and locations of change points and the sequence of underlying graphs as unknown quantities. Their algorithm combines an outer reversible-jump Metropolis-Hastings scheme, which proposes changes to the segmentation, with an inner SMC procedure that samples graph sequences and provides an unbiased estimate of their conditional likelihood. Adaptive tempering, dynamic resampling, and mutation steps are incorporated to improve the stability of particle-based inference in the resulting high-dimensional state space. This work establishes an important connection between Bayesian graph segmentation and particle-based computational methods, while illustrating the need to design inference algorithms that account for the dependence between the latent graph trajectory and the unknown temporal partition. 
%More generally, particle Gibbs methods with ancestor sampling offer an alternative means of exploring high-dimensional latent trajectories and provide a complementary methodological foundation for inference in complex dynamic models \citep{lindsten2014particle}. 
Such developments motivate further investigation of %particle-based
   inference strategies tailored to the joint structure of change points and evolving graphical models.

Despite such methodological advances, joint Bayesian inference for change points and evolving graph structures remains computationally challenging. 
The temporal segmentation and the underlying graph sequence are intrinsically coupled: a change in the segmentation modifies the observations associated with each regime, 
whereas the inferred graph structures provide information about the locations of structural transitions. 
%Consequently, effective posterior exploration requires an inference scheme that can accommodate uncertainty in both the discrete segmentation and the evolving dependence structure. 
Particle-based methods offer a flexible framework for effective posterior exploration, but their performance depends critically on the representation of the latent state and the design of the associated sampling and mutation mechanisms. 
%These considerations motivate the development of computational strategies that exploit the structure of DGGMs while facilitating efficient exploration of the joint posterior distribution over change points and graph configurations. 

In this work, we develop a tailored MCMC method utilising both conditional SMC (CSMC) and standard Metropolis-Hastings approaches for Bayesian inference in DGGMs. 
%with particular emphasis on the joint exploration of change-point configurations and evolving graph structures. 
Unlike \cite{10.1214/23-AOAS1801} -- who combine an outer reversible-jump MCMC scheme for updating change-point configurations with an inner particle filter for sampling graph sequences conditional on the proposed segmentation -- 
our approach incorporates both the graph and its associated integer-valued duration into a unified state for a Feynman-Kac model formulation, 
enabling their joint propagation within a single particle system. 
A distinctive feature of our method is that the tempered mutation steps operate directly on this joint graph and duration state space, facilitating joint exploration of graph structures and change-point durations. 
Specifically, we design \emph{two} complementary mutation moves: (i) a joint change-point and graph mutation that toggles a given time instance between a change-point and non-change-point state, 
updating the associated graph sequence consistently by introducing a graph transition at a newly created change point or merging adjacent segments by assigning the preceding graph to a removed change point; (ii)
and a graph-only mutation that selects existing change points and perturbs their associated graph structures using a prescribed transition kernel, while leaving the change-point configuration unchanged. 
These moves are embedded in a tempering scheme that progressively transitions through a sequence of intermediate target distributions, 
facilitating exploration of competing latent configurations before reaching the posterior target. We further introduce a Metropolis-Hastings mechanism for locally relocating change points within their temporal neighborhoods without changing their number, 
allowing previously identified structural transitions to be refined. %using the temporal information accumulated during filtering. 
Although tempering and mutation are also employed by \cite{10.1214/23-AOAS1801}, our approach integrates these techniques with joint graph and duration state propagation and targeted change-point relocation. 
This combination is designed to facilitate exploration of competing latent configurations, mitigate particle degeneracy, and allow earlier structural decisions to be revisited. 
In general,  our work provides a novel integration of tempered mutation and joint graph/duration state propagation for Bayesian change-point inference in a general class DGGMs.

The main contributions of this paper are summarised as follows:
\begin{itemize}
	\item[(i)] We set up a DGGM for change-point detection and formulate it as a Feynman-Kac model whose latent state combines the current graph and its integer-valued duration.
	\item[(ii)] We develop a tailored  MCMC algorithm for joint Bayesian inference on change points and graph structures, using particle-based tempered mutation moves and a Metropolis-Hastings change-point relocation step.
	\item[(iii)] We evaluate change-point and graph recovery on simulated data with $5$ to $20$ nodes and use related diagnostics to assess posterior exploration.
	\item[(iv)] We apply the method to weekly log returns from nine U.S.~industry portfolios from January 2019 to December 2021, quantifying posterior uncertainty in change-point locations and graph structures.
\end{itemize}
The remainder of the paper is organized as follows. Section~\ref{sec: DGGM} presents the model and its accompanying Feynman-Kac representation for an appropriately defined unified latent state. 
Section~\ref{sec: mcmc_dgm} introduces the proposed MCMC algorithm for DGGMs. 
Section~\ref{subsec: simulation} reports numerical results on simulated data and Section~\ref{subsec: real_data} applies the method to weekly logarithmic returns from nine U.S. industry portfolios over January $2019$-December $2021$. 
Section~\ref{sec: conclusion} concludes and discusses directions for future research.

\section{Dynamic Graphical Models with Change Points}
\label{sec: DGGM}    
\subsection{Gaussian Graphical Models}

A GGM represents the conditional dependence structure of a multivariate Gaussian distribution via an undirected graph. Let $G=(V,E)$ be an undirected graph with node set $V=\{1,\ldots,p\}$, $p\ge 1$, and edges $E\subseteq\{(j,k):1\leq j<k\leq p\}$. One is given $n\ge 1$ independent observations in $\mathbb{R}^{p}$, denoted $Y^{(1:n)}$, with $Y^{(i)}\sim\mathcal{N}_p(0,K^{-1})$, $1\le i\le n$, where $K$ is a symmetric positive-definite precision matrix. A fundamental property of GGMs is that, for distinct nodes $j$ and $k$:
\[
Y_j\perp Y_k\mid Y_{V\setminus\{j,k\}}
\quad\Longleftrightarrow\quad
K_{jk}=0.
\]
I.e., an edge $(j,k)\in E$ corresponds to a nonzero off-diagonal entry $K_{jk}$, whereas absence of an edge implies independence between the two variables conditionally on all remaining ones. Thus, the graph $G$  determines the sparsity pattern of $K$ and graph structure learning is linked to precision-matrix estimation. The likelihood of the $n$ observations writes as follows -- up to a factor independent of $K$: 
\begin{align}
	\label{eq:likelihood}
	p(Y^{(1:n)}\mid K)
	\propto |K|^{n/2}
	\exp\left\{-\tfrac{1}{2}\operatorname{tr}(KS)\right\},
	\qquad
	S=\sum_{i=1}^{n}
	Y^{(i)}(Y^{(i)})^\top.
\end{align}

A Bayesian GGM places a prior $p(G)$ on the graph and a conditional law $p(K\,|\,G)$ on the precision matrix, allowing posterior inference on both the graph structure and the associated dependence parameters. A common choice for $p(K|G)$ is the $G$-Wishart distribution $\mathcal{W}_G(\delta,D)$~\citep{roverato2002hyper}, for $\delta>2$ and $D$ a positive-definite $p\times p$ matrix, which has the following pdf:
   \begin{align*}
   p(K \mid G,\delta,D)
=
\frac{1}{I_G(\delta,D)}
|K|^{(\delta-2)/2}
\exp\!\left\{-\tfrac{1}{2}\operatorname{tr}(DK)\right\},
\qquad K\in\mathcal{P}_G,
\end{align*}
for a normalising constant $I_{G}(\delta,D)$.
The support $\mathcal{P}_G$
consists of the cone of symmetric positive-definite matrices with zero off-diagonal entries at positions corresponding to edges absent from $G$.
This prior is conjugate to the Gaussian likelihood (\ref{eq:likelihood}), yielding a $G$-Wishart full conditional for $K$. % given $G$ and the observations. 
The choice of $p(G)$ can further encode assumptions about graph complexity; e.g., uniform and sparse graph priors represent alternatives ranging from limited prior information about graph structures to a preference for parsimonious graphs.
	
In a static GGM, a single graph describes the conditional dependence structure   throughout the observation sequence. In many applications, however, these relationships may evolve over time, with the graph remaining unchanged during a regime but changing at a random number of unknown time points. The class of DGGMs of interest in our work captures this behavior by allowing the graph structure, together with its associated precision matrix, to evolve across segments separated by change points. Consequently, Bayesian inference in this setting requires learning both the locations of structural changes and the corresponding sequence of graphs. To represent the persistence of graph structures between change points explicitly, we introduce a hierarchical state-space formulation in the next subsection, in which the latent state records both the current graph and the elapsed time since the most recent change point.
	
\subsection{Hierarchical Formulation of the Dynamic Gaussian Graphical Model}
\label{subsec: dgg_model}
To encode the persistence of a graph between successive change points, we introduce the hidden state
$X_t = (d_t, G_t)$, $t = 1, \ldots, T$, for some time horizon $T> 1$,
where $G_t$ is the graph active at time $t$ and the duration $d_t$ is the number of time instances up-to (and including) time $t$ since (and including) the time of the most recent change point (denoted $s_t$). That is, $d_t = t - s_t + 1$, with $1\le s_t\le t$, $d_t\ge 1$. 
%Equivalently, if $s_t$ denotes the most recent change-point time before $t$, then $d_t = t - s_t + 1$.
Incorporation of the duration $d_t$ within the state variable $X_t$ is of high importance for the purposes of setting up a manageable model structure, as $\{X_t\}_{t=1}^{T}$ will be a \emph{Markovian process} upon consideration of independent sojourn times amongst change points. 
This approach for formulating a Markov chain is used e.g.~in \cite{fear:11, yild:13}, though the hidden state is such previous works does on involve graph structures. 

In detail, our class of DGGMs is specified through a hierarchical formulation, with initial variates:
\begin{align} 
	G_1 \sim p(G_1); \qquad K_1 \mid G_1 \sim \mathcal{W}_{G_1}(\delta, I_p); \qquad Y_1 \mid K_1 \sim \mathcal{N}_p(0, K_1^{-1}),
\label{eq:X1}
\end{align}
so that $X_1 = (1,G_1)$. The model then develops as follows at time $t+1$, with $1\le t\le T-1$, given $X_{t}$, $K_{t}$, $Y_{t}$, for the probability $\rho_{t+1}(X_t)\in[0,1]$ of a new change point appearing at time $t+1$ specified later via the assumed distribution of the sojourn times between change points:
\begin{align} 
	&X_{t+1} \mid X_t \sim \rho_{t+1}(X_t) \, \delta_1(d_{t+1}) \, p_{\mathrm{cp},t+1}(G_{t+1} | G_t) 
	+ \bigl(1 - \rho_{t+1}(X_t)\bigr) \, \delta_{d_t+1}(d_{t+1}) \, \delta_{G_t}(G_{t+1}); \label{eq:pX}
	\\[0.2cm] 
	&K_{t+1} \mid K_t, X_{t+1} 
	\sim \1_{\{d_{t+1}=1\}}\,\mathcal{W}_{G_{t+1}}(\delta, I_{p}) 
	+ \1_{{\{d_{t+1}>1\}}}\,  \delta_{K_t}(K_{t+1}); \nonumber 
	\\[0.2cm]
	&Y_{t+1} \mid K_{t+1} \sim \mathcal{N}_p(0, K_{t+1}^{-1}). \nonumber 
\end{align}
Here, $Y_{1:T}$ is the sequence of observations,
$K_{1:T}$ the precision matrices and $G_{1:T}$ the corresponding underlying undirected graphs encoding the conditional independence structure. 
Also, 
    %$\mathcal{W}_{G_{t+1}}(\delta,I_p)$ represents the $G$-Wishart distribution given graph $G_t$, with hyper-parameter $\delta> 2$ and the identity $I_p$ as the rate matrix, while 
$\delta_x(\cdot)$ denotes a point mass at $x$ and indicator $\mathbbm{1}_{A}$ is equal to one when condition $A$ is satisfied and zero otherwise. 
	%$d_{t+1}=1$ indicates that time $t+1$ corresponds to the beginning of a new segment.
Function $\rho_{t+1}(X_t)$ governs the probability of initiating a new segment at time $t+1$; when this indeed happens, we have that $d_{t+1}=1$, the graph evolves according to the transition kernel $p_{\mathrm{cp},t+1}(G_{t+1}| G_t)$ and $K_{t+1}$ regenerates, otherwise the current segment persists, with $d_{t+1}=d_t+1$, $G_{t+1}=G_t$ and $K_{t+1}=K_t$.
Thus, the model is constructed by first having $X_{1} = (d_1,G_1)$, $K_1$, $Y_1$, and subsequently, 
for each given $t$, making a Markovian step forward to obtain $X_{t+1}$, $K_{t+1}$, 
and $Y_{t+1}$. %Note that $d_{t} = 1$ indicates that a new segment starts at time $t$, 
	%otherwise the current segment continues, the graph is unchanged, and the precision matrix is carried forward.
	
\begin{figure}[ht!]
	\centering
	\includegraphics[width=1\linewidth]{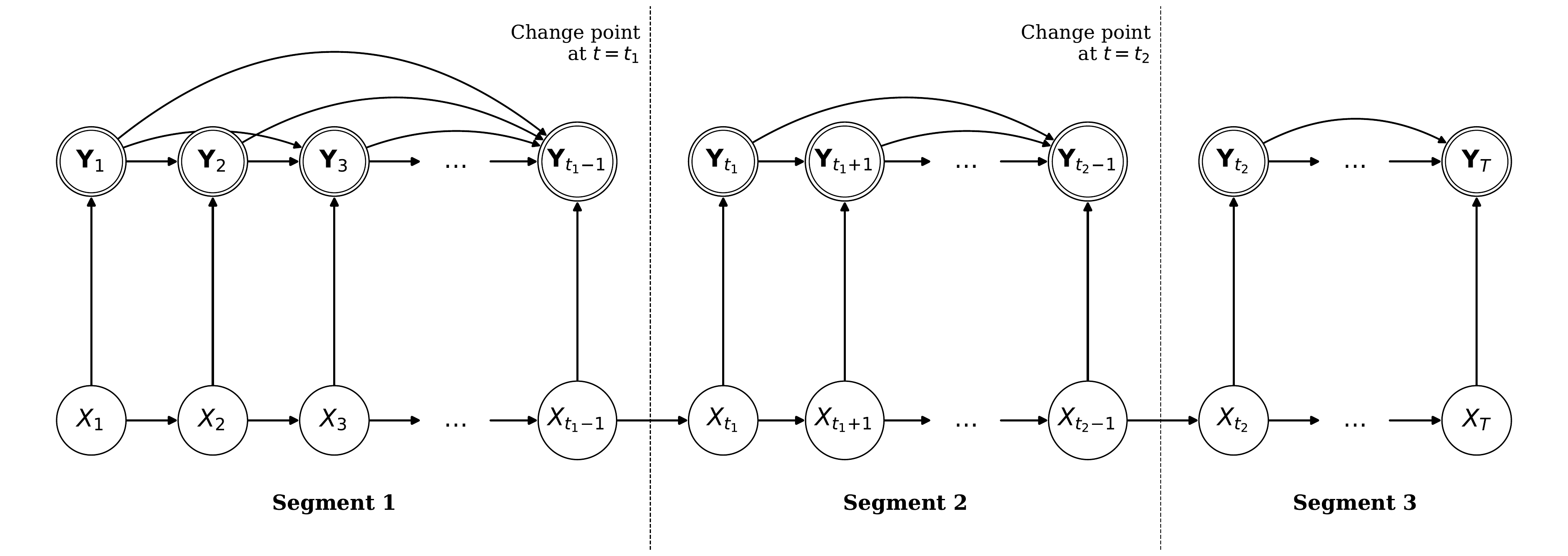}
	\caption{Schematic illustration of the class of DGMMs we consider with two $\kappa=2$ change points -- at times $\tau_1$ and $\tau_2$ -- that  partition the temporal sequence into three segments. The latent graphical states $X_t$ and corresponding observations $Y_t$ are shown across the sequence, with the change points marking transitions between successive regimes.}
	\label{fig: dgm_rep}
\end{figure}

We note that the precision matrix $K_t$ is not included in the state variable $X_t=(d_t,G_t)$. 
In particular, the matrices $K_{1:T}$ 
are analytically integrated out when fitting the model. %characterizing the dependence structure of the observations. 
Such a formulation reduces significantly the dimension of the space and simplifies the accompanying  computational methodologies. %while preserving the graphical dependence induced by the latent precision matrices. 
Figure~\ref{fig: dgm_rep} provides the DAG (directed acyclic graph) representation of our class of DGGMs after integrating out $K_{1:T}$.
	
To characterize the evolution of the sojourn times between change points  %$d_t$ 
within the hierarchical model, let $1\equiv \tau_0 < \tau_1 <\cdots< \tau_{\kappa} \le T$ denote the collection of change-points, of a random number $\kappa\ge 0$.  Given $\tau_{k-1}< T$, for some $1\le j\le \kappa+1$, let $L_k$ 
denote the duration of the current segment (started at $\tau_{k-1}$, and assumed for the moment to be unconstrained by the total length $T$) and define its conditional probability mass function (pmf), given the current graph $G_{\tau_{k-1}}$, by:
\begin{align*}
h(\ell \mid G_{\tau_{k-1}}) = \Pr(L_k=\ell \mid G_{\tau_{k-1}}), \qquad \ell \ge 1,%\le T-\tau_{j-1}+1,
\end{align*}
with corresponding cumulative distribution function (cdf):
\begin{align*}
H(\ell \mid G_{\tau_{k-1}}) = \sum_{r=1}^{\ell} h(r \mid G_{\tau_{k-1}}).
\end{align*}
In terms of the time index $t$, for $s_t$ as defined earlier in this subsection, we have that $X_t=(d_t,G_t) \equiv (t-s_t+1,G_{s_t})$. 
The probability of initiating the $j$th segment at time $t+1$, for $t+1\le T$, is then characterized by the corresponding hazard function:
\begin{align}
	\rho_{t+1}(X_t) &=
	\Pr(L_{k}=d_t \mid L_{j}\ge d_t, G_t)
	\nonumber 
	\\
	&\equiv \Pr(d_{t+1}=1 \mid X_t)
	= \frac{h(d_t \mid G_t)}
	{1-H(d_t-1 \mid G_t)}.
	\label{eq:state-sojourn-hazard}
\end{align}
We note that, from (\ref{eq:pX}), the Markovian dynamics of $X_{1:T}$ only require the use of the hazard function $\rho_{t+1}(X_t)$, and for simplicity this can be specified as in (\ref{eq:state-sojourn-hazard}) via consideration of an unconstrained distribution selected for the sojourn times.
To summarise, the probability of a change point at time $t+1$ depends on the elapsed duration of the current segment, $d_t$, and, more generally, on the conditional distribution of the segment duration under the current graph $G_t$.

To discourage overly short segments, we will typically set a condition of minimum duration $m$ for each each segment,  for some $1\le m\le T$.
For consistency, we also require that the last segment has such a minimum length $m$. 
We thus define the set of permitted values for $L_j$: 
\begin{align*}
A(d_t,\tau_{k-1}) := \big\{d_t\le L_k\le T-m-\tau_{k-1}+1\} \bigcup \big\{L_k=T-\tau_{k-1}+1 \big\}.
\end{align*}
In practice, one can simply set the hazard function $\rho_{t+1}(X_t)$ obtained from an unconstrained sojourn distribution equal to zero for a time $t+1\notin A(d_t,\tau_{k-1})$, with $t> \tau_{k-1}$. 
The minimum-duration constraint provides additional control over temporal persistence. A related strategy is adopted by~\cite{10.1214/23-AOAS1801}, where a minimum-span constraint on consecutive change points is imposed, alongside a truncated geometric prior on the total number of change points. 

\subsection{Feynman-Kac Model Formulation}
After integrating out the precision matrix under the $G$-Wishart prior, the marginal likelihood of the observations along the segment from $t=\tau_{k-1}$ to $t=\tau_k-1$,  conditionally on the graph $G_{\tau_{j-1}}$ writes as:
\begin{align}
	\label{eq:state-segment-likelihood}
	p(Y_{\tau_{k-1}:(\tau_{k}-1)} \mid G_{\tau_{k-1}})
	= (2\pi)^{-(\tau_k-\tau_{k-1}) p/2}\cdot  
	\frac{I_{G_{\tau_{k-1}}}\big((\delta + \tau_k-\tau_{k-1}, I_p + D_{\tau_{k-1}:(\tau_{k}-1)}\big)}{I_{G_{\tau_{k-1}}}(\delta, I_p)},
\end{align}
where we set, for $0\le s\le t\le T$:
\[
D_{s:t} = \sum_{r=s}^{t} Y_r Y_r^{\top}.
\]
Expression \eqref{eq:state-segment-likelihood} will be  of use in the computational methods for fitting the model to data.
In general, the posterior distribution of the signal $X_{1:T}$ given the data $Y_{1:T}$ writes as a Feynman-Kac model of the form: 
\begin{equation}
	p(X_{1:T}\,|\,Y_{1:T}=y_{1:T}) = const.\times \prod_{t=1}^{T}
	\Big\{\,P_t(X_{t}\,|\,X_{t-1})\times V_t(X_{t})\,\Big\},
	\label{eq:FK-model}
\end{equation}
with $P_t(X_{t}\,|\,X_{t-1})$ denoting the Markov transition determined in (\ref{eq:pX}) and $V_t(X_t)\equiv V_t(d_t,G_t)$ being the `potential' defined as follows: \vspace{0.2cm}
\begin{equation}
	V_t(X_t) = \left\{
	\begin{array}{ll}
		\frac{p(Y_{s_t:t} \mid G_t)}{p(Y_{s_{t-1}:(t-1)} \mid G_{t-1})}, & \quad \textrm{if}\,\,d_t>1,  \\[-0.1cm]
		& \\ p(Y_{t}\,|\,G_t) & \quad \textrm{if}\,\,d_t=1.
	\end{array}
	\right.
	\vspace{0.2cm}
	\label{eq:potential}
\end{equation}
By convention, for $t=1$ we have $P_1(X_1|X_0)\equiv P_1(X_1)$, with the latter distribution determined via the dynamics in (\ref{eq:X1}). 
The Feynman-Kac formulation  in (\ref{eq:FK-model}) allows for access to a large amount of methodology \citep{andrieu_pmcmc} giving rise to particle-based MCMC transitions that preserve the target posterior (\ref{eq:FK-model}).
\begin{rmk}
\label{rmk:simplifyV}
Considering (\ref{eq:potential}), note that when $d_t>1$ we have $s_t\equiv s_{t-1}$ and $G_t\equiv G_{t-1}$. Thus, for consecutive time instances $t=t^-,t^-+1,\ldots, t^+$ ($t^-<t^+$) without a change point, we have the simplified expression, for $G=G_{t^-}=G_{t^+}$:
\begin{align*}
V_{t^-}(X_{t^-})\,V_{t^-+1}(X_{t^-+1})\,\cdots\, V_{t^+}(X_{t^+}) \equiv \tfrac{p(Y_{s_{t^-}:t^+}|G)}{p(Y_{s_{t^-}:(t^--1)}|G)}.
\end{align*}
\end{rmk}
\begin{rmk}
The typically intractable (except for decomposable graphs) normalising constant of the $G$-Wishart distribution appearing in (\ref{eq:state-segment-likelihood}) is one of the major computational costs for the MCMC algorithms we present in the sequel. We note that we use a standard Monte Carlo approach to approximate this constant \citep{atay:05}.
\end{rmk}
\subsection{Indicative Full Model Specification}

To complete the specification of the DGGM, one can assign an Erd\H{o}s--R\'enyi prior to the initial graph $G_1$ (though several other options can also be considered), under which each potential edge is independently included with a prespecified probability $q\in (0,1)$ ($q$ is treated as a hyper-parameter). 
That is:
\begin{equation*}
	p(G_1)=const.\times q^{|G_1|}(1-q)^{\binom{p}{2}-|G_1|},
\end{equation*}
where $|G_1|$ denotes the number of edges in $G_1$. 
When a new segment is initiated at time $t+1$, a choice for the kernel  $p_{\mathrm{cp},t+1}(G_{t+1} | G_t)$ is one that evolves $G_t$ to $G_{t+1}$ according to the following transition mechanism:
%
%\begin{align*}
%    \Delta G_{t+1} \overset{\mathrm{iid}}{\longsim}
%    \mathrm{Bernoulli}(\tfrac{2z_0}{p-1}); \qquad G_{t+1} = (G_t+\Delta G_{t+1}) \bmod 2,
%\end{align*}
%%
%for some hyper-parameter $z_0\in (0,\tfrac{p-1}{2})$.
%Here, $G_t$ and $\Delta G_{t+1}$ are to be interpreted as adjacency matrices, and the transition is understood element-wise. 
\begin{align*}
	&G_{t+1} = \left|G_t+\Delta G_{t+1}\right| \bmod 2,\\
	&\Delta G_{t+1} \overset{\mathrm{iid}}{\sim}
	\mathrm{Bernoulli}\left(p_{g}\right).
\end{align*}
where $p_g\in(0,1)$ is a hyper-parameter governing the graph transition by controlling the probability that an individual edge changes its inclusion status at a change point. In particular, setting $p_g=2z_0/(p-1)$, for the hyper-parameter $z_0\in[0,1]$, recovers a sparse graph-update prior.
Thus, $\Delta G_{t+1}$ determines the set of edges whose inclusion status is toggled, with the modulo-two operation ensuring that each updated entry remains binary. 
For convenience, both here and in other places in the paper we use $G$ interchangeably to denote both a graph and its corresponding adjacency matrix. 

In terms of the sojourn times, a simple choice is that of a Geometric distribution:   
%We first consider the case in which the sojourn-time distribution is independent of the current graph and follows 
%a geometric distribution:
%
\begin{equation*}
h(\ell)=\rho(1-\rho)^{\ell-1}, \qquad \ell\geq 1,
\end{equation*}
where $\rho\in(0,1)$ is a hyper-parameter, which gives a constant hazard $
\rho_{t+1}(X_t)\equiv\rho.
$ %More precisely, the state space Substituting this specification into the general hazard expression in~\eqref{eq:state-sojourn-hazard} yields a constant hazard,
%
%$\
%\rho_{t+1}(X_t)\equiv\rho.
%$
%
Thus, under this choice, the probability of initiating a new segment does not depend on either the current graph or the already elapsed segment duration. Parameter $\rho$ controls the temporal granularity of the evolving graphical model: smaller values favour longer and more persistent segments, whereas larger values allow more frequent changes in the underlying graph structure. 

\section{MCMC Algorithm for Dynamic GGMs}
\label{sec: mcmc_dgm}
	
\subsection{Overview of the Main Algorithm}
\label{subsec: overview_main}
    
Direct posterior inference for the proposed DGGM is challenging as the latent state is high-dimensional and involves a complex dependence structure between sequences of change points and graphs. Indicatively, modifications to the change-point configuration can often induce substantial changes in the associated graph sequence. 
As a result, conventional MCMC schemes %operating directly on the latent space 
may suffer from poor mixing. 
%whose evolution is governed by the segment structure. 
To address this challenge, we develop a tailored MCMC algorithm that combibes a particle-based CSMC method with a standard Metropolis-Hastings approach that proposes to relocate the change points. 

CSMC exploits the sequential state-space structure of the model and performs posterior inference in a particle-based MCMC framework~\citep{andrieu_pmcmc}. 
As observations arrive sequentially, a particle system representing the filtering distribution of the latent signal $X_t=(d_t,G_t)$ at the current instance $t$ is propagated forwards in time up-to the final horizon $T$. The complete algorithm gives rise to a Markov kernel that preserves the target posterior $p(X_{1:T}|Y_{1:T})$.  
%deliver approximate the evolving posterior distribution of the latent change-point and graph states~\citep{del_smc_sampler}. 
To improve the robustness of the particle-filtering part of the algorithm and mitigate particle degeneracy, we
incorporate tempered mutation steps. Such an addition corresponds formally to a user-specified extension of the initial Feynman-Kac model in (\ref{eq:FK-model}) via addition of additional transition kernels and potentials.
%The objective of tempering is to flatten the original potentials, so that then the addition of appropriate Markov steps can allow particles more of an opportunity to move towards areas supported by the likelihood~.
Specifically, using a pre-computed sequence of  temperatures, the method constructs a sequence of intermediate target laws that interpolate between a flatter distribution and the posterior target (or, more precisely, the `local' target/posterior at the current time $t$), 
thereby facilitating more efficient exploration of the state space before the particles reach the full target distribution \citep{10.1023/A:1008923215028, 6f36120e-0c18-34ef-a52f-a276efbc72ce, 6f12fb4d-f589-345e-81dd-7643754046d2}.
At each temperature level, the mutation kernel jointly rejuvenates the latent change-point and graph components: 
the change-point configuration is explored through reversible local moves that either remove an existing change point or introduce a new one, 
while the associated graph is updated through stochastic perturbations of its edge structure.
By allowing these moves to operate over progressively sharpened target distributions, 
the tempered mutation facilitates transitions between competing segmentations 
and graph configurations that may otherwise be difficult to explore when targeting directly the posterior distribution.

In addition, %because the above-described sequential particle updates alone may be ineffective in relocating previously identified change points, 
to further facilitate mixing, we introduce an additional standard (i.e.~not particle-based) Metropolis-Hastings step that proposes local perturbations of change-point locations within their temporal neighborhoods. 
This global rejuvenation mechanism enables the algorithm to revise the locations of structural changes in light of the complete information accumulated during the filtering procedure, 
thereby complementing the local sequential exploration provided by the particle system. 

The resulting algorithm combines online posterior propagation with tempered particle rejuvenation and targeted change-point relocation, 
providing a flexible and computationally effective framework for inference on the evolving dependence structure of high-dimensional DGGMs.%\\
%UP-TO HERE, 13 NOV.
		
\subsection{Conditional SMC for DGGMs}
\label{subsec: csmc}
    
\subsubsection{Standard CSMC}

CSMC provides a powerful particle-based MCMC framework for posterior inference in sequential latent-variable models. 
%Rather than generating independent approximations of the smoothing distribution, 
CSMC implements a conditional particle filter where the current MCMC sample for $X_{1:T}$ is treated as a reference trajectory which is retained while the remaining particles are propagated according to the underlying latent-state model. 
The method provides an update of the reference trajectory that preserves the posterior distribution $p(X_{1:T}|Y_{1:T})$ while exploiting the sequential structure of the model to propose global updates of the latent path. 
Such an update is particularly attractive in models with high-dimensional or strongly time-dependent latent trajectories, for which conventional single-site MCMC updates may exhibit poor mixing.
The developed DGGM presents additional challenges beyond those that might arise in a conventional Feynman-Kac model. 
The latent state at time $t$ is given by $X_t=(d_t,G_t)$, where $G_t$ denotes the current graph and $d_t$ represents the 
integer-valued duration time for $G_t$. 
Thus, the latent state space combines a discrete graphical structure with an integer-valued temporal component. 
In addition, after integrating out the precision matrix, the observation distribution at a time instance depends on the observations accumulated since the most recent change point, rather than only on the current data point as in standard Feynman-Kac models. 

The CSMC framework provides a key mechanism for sequentially exploring the joint evolution of the graph and the change-point structure. 
To prepare the ground for the more involved method that makes use of tempering/rejuvenation, we present as pseudocode in Algorithm~\ref{alg: pg_dgm_alg} the implementation of the  standard CSMC algorithm.
In more detail,
particles $$X_{t-1}^{(1:N)} = (d_{t-1}^{(1:N)}, G_{t-1}^{(1:N)})$$ are propagated to time $t$ via their transition distribution, to provide:
$$ X_t^{(j)}\sim P_{t}(X_t\,|\,X_{t-1}^{a_{t-1}^{(j)}}),  \qquad 1\le j \le N,$$ 
with $a_{t-1}^{(j)}$ denoting the ancestor of $X_t^{(j)}$ at $t-1$, 
and  $X_t^{(j)}$ is assigned the weight 
$V_t(X_{t}^{(j)})$. The described procedure is a standard Monte Carlo approximation of the Feynman-Kac model (\ref{eq:FK-model}) \citep{delmoral2004feynman}.

The additional tempered mutation introduced in Subsections \ref{subsec:mut}--\ref{subsec:mut2} 
provides further rejuvenation and targeted exploration of the challenging state space.\vspace{0.2cm}

\begin{algorithm}[H]
\caption{Standard CSMC for Dynamic GGMs}
\KwIn{Observations $Y_{1:T}$; number of particles $N$; number of MCMC iterations $I$; initial reference trajectory $X_{1:T}^{\text{ref}} = (d_{1:T}^{\text{ref}}, G_{1:T}^{\text{ref}})$.\vspace{0.1cm}}
\KwOut{Markov chain $\{X_{1:T}^{(i)}\}_{i=1}^{I}$ targeting the posterior $p(X_{1:T}\,|\,Y_{1:T})$.\vspace{0.2cm}}

\For{$i = 1$ \KwTo $I$}{  
    \vspace{0.2cm}
    
    \For{$t = 1$ \KwTo $T$}{ \vspace{0.2cm}
     Fix first particle at $X_t^{(1)} = X_t^{\text{ref}} = (d_t^{\text{ref}}, G_t^{\text{ref}})$ \; \vspace{0.1cm}
    
    If $t>1$, fix first ancestor index at $a_{t-1}^{(1)}=1$  \;\vspace{0.1cm}
    
    If $t>1$, for $j \neq 1$, sample ancestor indices $a_{t-1}^{(j)} \sim \text{Multinomial}(w_{t-1}^{(1:N)})$\;\vspace{0.03cm}
    For $j \neq 1$, sample $X_t^{(j)} = (d_t^{(j)}, G_t^{(j)}) \sim P_t(X_t \,|\,X_{t-1}^{(a_{t-1}^{(j)})})$\; \vspace{0.1cm}
    %\tcp{\textbf{Ancestral Sampling for Reference Particle}}
    Compute the particle weights: $W_{t}^{(j)} = V_{t}(X_t^{(j)})$\;\vspace{0.1cm} 
    Normalize weights: $w_{t}^{(j)} = W_t^{(j)} \big/ \sum_{k=1}^{N} W_{t}^{(k)}$\;\vspace{0.2cm}          
    } \vspace{0.2cm}
    Sample trajectory index $b_T \sim \text{Multinomial}(w_T^{(1:N)})$\; \vspace{0.1cm}
    Set $X_T^{(i)} = X_T^{(b_T)}$\; \vspace{0.2cm}
    \For{$t = T-1$ \KwTo $1$}{ \vspace{0.2cm}
        Set $b_t = a_{t}^{(b_{t+1})}$\;\vspace{0.1cm}
        Set $X_t^{(i)} = X_t^{(b_t)}$\; \vspace{0.2cm}
    }\vspace{0.2cm}
    Update reference trajectory $X_{1:T}^{\text{ref}} \leftarrow X_{1:T}^{(i)}$\;
}
\label{alg: pg_dgm_alg}
\end{algorithm} 
	
\subsubsection{Mutation of the Change-Point Configuration and Graph Structure}
   \label{subsec:mut}
   
To improve the robustness of the particle approximation and mitigate particle
degeneracy, we incorporate a tempered mutation kernel within the standard CSMC. The mutation step performs user-specified local MCMC moves, with the latter having the property of preserving the smoothing distribution of the latent state up-to the current time point. %targeting the conditional
%distribution of the latent state at a fixed time point, 
Such mutation steps rejuvenate the
particle population upon application of propagation and resampling. 
%Importantly, the mutation
%jointly accounts for uncertainty in the change-point configuration and the
%associated graph structure. 
By introducing a sequence of intermediate tempered
targets, the particles are allowed to move gradually from a flattened
distribution towards the current target. Such steps can facilitate transitions
between competing segment configurations and improve exploration of the graph
space.

Let $X_t=(d_t,G_t)$ denote the state at time $t$. %where recall that $d_t$
%is the current sojourn time and $G_t$ is the graph associated with the current
%segment. 
%Let:
%$$X_{t-1}^{(a_{t-1}^i)}=(d_{t-1}^{(a_{t-1}^i)},G_{t-1}^{(a_{t-1}^i)})$$ 
%denote the predecessor state
%along the lineage of particle $i$. 
The unnormalised `local'
target distribution is defined as:
\begin{align*}
	\pi_t(X_t \mid X_{t-1},Y_{1:t})
	\propto
	P_t(X_t\mid X_{t-1})
	\cdot V_t(X_t).
\end{align*}
%where $\mathbf{Y}_{s_t:t}$ denotes the observations belonging to the current
%segment implied by the state $d_t$. 
%The corresponding tempered target is defined as: 
%
%\begin{align*}
%\pi_{t,\phi}(X_t \mid X_{t-1}^{(a_{t-1}^i)},Y_{1:t})
%\propto
%p(X_t\mid X_{t-1}^{(a_{t-1}^i)})\cdot V(X_t)^{\phi},
%\qquad \phi\in[0,1].
%\end{align*}
%
Consideration of an increasing set of temperatures, $\phi_{t,l}\in[0,1]$, $0\le l\le L_t$, $L_t\ge 1$, gives rise to the sequence of tempered local target distributions: 
\begin{align}
   \label{eq:pi_phi}
	\pi_{t,\phi_{t,l}}(X_{t,l}\mid X_{t-1,L_{t-1}})
	\propto
	P_t(X_{t,l}\mid X_{t-1,L_{t-1}})\cdot V_t(X_{t,l})^{\phi_{t,l}}.
\end{align}
Here, $\phi_{t,0}\equiv 0$,  $\phi_{t,L_t}\equiv 1$. Thus $\pi_{t,\phi_{t,L_t}}$ corresponds to the full local posterior target at time $t$, whereas smaller
temperature values flatten the likelihood term and  facilitate local
exploration. 
By construction, the sequence $\{\phi_{t,l}\}$ has been determined off-line (we descibe in detail this procedure in  Subsection \ref{subsec:tempering_and_resample}) under the requirement that  $	\pi_{t,\phi_{t,l-1}}$ is an effective importance sampling proposal for $\pi_{t,\phi_{t,l}}$, $l \ge 1$. A critical remaining part of the overall algorithm is the specification of the \emph{mutation kernels}, $K_{t,l}(X_{t,l}\,|\,X_{t,l-1},X_{t-1,L_{t-1}})$, $1\le l \le L_{t}$. These correspond to Metropolis-Hastings transitions, with $K_{t,l}(X_{t,l}\,|\,X_{t,l-1},X_{t-1,L_{t-1}})$
selected to be reversible 
w.r.t.~$\pi_{t,\phi_{t,l-1}}(X_{t,l-1}|X_{t-1,L_{t-1}})$, in the sense that:  
\begin{align*}
	&\pi_{t,\phi_{t,l-1}}(dX_{t,l-1}\,|\,X_{t-1,L_{t-1}})\, K_{t,l}(dX_{t,l}\,|\,X_{t,l-1},X_{t-1,L_{t-1}}) \\%&\qquad 
       = \, &\pi_{t,\phi_{t,l-1}}(dX_{t,l}\mid X_{t-1,L_{t-1}})\,K_{t,l}(dX_{t,l-1}\,|\,X_{t,l},X_{t-1,L_{t-1}}).
\end{align*}
The construction of these transition kernels is described in detail later in the paper in Subsections \ref{subsec:mut1}--\ref{subsec:mut2}. Using the Feynman-Kac terminology, one now works with a new Feynman-Kac model defined on an extended state space. In particular, the target posterior distribution now writes as: 
\begin{align}
	%&p_{\mathrm{FK}}(X_{t,l};1\le l<L_t, 1\le t\le T) 
 %      = \nonumber \\[0.1cm]  &\qquad\qquad const.\times \prod_{t=1}^{T}\,
	%\Bigg\{\,\prod_{l=1}^{L_t}\,\Big[\,K_{t,l}(dX_{t,l}\,|\,X_{t,l-1},X_{t-1,L_{t-1}})\times V_t(X_{t,l})^{\phi_{t,l}-\phi_{t,l-1}}\,\Big]\,\Bigg\},
	&p_{\mathrm{FK}}(X_{t,l};1\le l<L_t, 1\le t\le T) \nonumber \\
    = \, & const.\times \prod_{t=1}^{T}\,
	\Bigg\{\,\prod_{l=1}^{L_t}\,\Big[\,K_{t,l}(dX_{t,l}\,|\,X_{t,l-1},X_{t-1,L_{t-1}})\times V_t(X_{t,l})^{\phi_{t,l}-\phi_{t,l-1}}\,\Big]\,\Bigg\},       
	\label{eq:FK-model-extended}
\end{align}
under the conventions $X_{0,L_0}=\emptyset$, $X_{t,0}=\emptyset$ and $K_{t,1}(dX_{t,1}\,|\,X_{t-1,L_{t-1}})\equiv P_t(X_{t,1}|X_{t-1,L_{t-1}})$, for $1\le t\le T$.

\begin{rmk}
Note that the under the extended target posterior in (\ref{eq:FK-model-extended}) the marginal distribution of $(X_{1,L_1},\ldots, X_{T,L_T})$ is that of the original target in (\ref{eq:FK-model}). That is: 
\begin{align*}
p(X_{1,L_1},\ldots, X_{T,L_T}\,|\,Y_{1:T}=y_{1:T}) =
const.\times \prod_{t=1}^{T}
		\Big\{\,P_t(X_{t,L_t}\,|\,X_{t-1,L_{t-1}})\times V_t(X_{t,L_t})\,\Big\}.
\end{align*}
The fact that the marginal joint distribution of the variables $(X_{1,L_1},\ldots, X_{T,L_T})$ is analytically available will be important for the construction (and correctness) of the overall MCMC algorithm which will combine particle-based MCMC steps (defined on the extended state space) with standard ones (defined on the original state space).   
\end{rmk}
    
\begin{rmk}
To simplify the notation, in Subsections \ref{subsec:mut1}--\ref{subsec:mut2} that follow and which define the mutation steps, we will write simply: 
\begin{equation*}
\pi_{t,\phi}(X_{t}\,|\,X_{t-1})
		\propto
		P_t(X_{t}\mid X_{t-1})\cdot V_t(X_{t})^{\phi}.
\end{equation*}
That is, we will consider an arbitrary target tempered distribution, without involving the full sequence of temperatures at time $t$ used in the actual implementation. 
The specification of such a $\pi_{t,\phi}$ suffices for the definition of the mutation steps.
We will re-instate the notation that makes use of the position $l$ in the sequence $1,2,\ldots,L_t$   of mutation steps at time-step $t$, at Subsection 
\ref{subsec:tempering_and_resample} when one needs to refer to the overall tempering/mutation approach. 
\end{rmk}

\subsubsection{Mutation Step: First Type}
\label{subsec:mut1}
In the first type of mutation step, the change-point configuration is updated by proposing a transition between the
two duration states that are admissible given the predecessor state. Specifically,
the duration proposal is defined as:
\begin{equation*}
q_d(d_t' \mid d_t,d_{t-1})
=
\delta_1(d_t')\,\1_{\{d_t=d_{t-1}+1\}}
+
\delta_{d_{t-1}+1}(d_t')\,\1_{\{d_t=1\}}.
\end{equation*}
Thus, when the current state is one of continuation, i.e.~$d_t>1$, the kernel $q_d(\cdot|\cdot)$ proposes 
a change point by setting $d_t'=1$. Conversely, if the current
state corresponds to the beginning of a segment, so $d_t=1$, the proposal reverts
to the compatible continuation state,
$d_t'=d_{t-1}+1$. This construction ensures that: (i) the proposed duration
remains consistent with the segment evolution implied by the predecessor state; (ii) importantly, a scenario for the introduction of a change point is provided. 
Conditionally on $d_t'$, the graph proposal is specified by:
\begin{align*}
q_G(G_t' \mid d_t', G_t,G_{t-1})
=
q_{\mathrm{cp}}(G_t'\mid G_t)\,\1_{\{d_t'=1\}}
+
\delta_{G_{t-1}}(G_t')\,\1_{\{d_t'>1\}}.
\end{align*}
Thus, when a new change point is proposed, the graph is simultaneously
updated through a local-type graph proposal
$q_{\mathrm{cp}}(\cdot\,|\,G_t)$. When the proposed state corresponds to
a continuation of the previous segment, the graph is deterministically constrained
to coincide with the predecessor graph,
i.e.~$G_t'=G_{t-1}$. 

%The overall joint proposal kernel can therefore be
%written as: 
%%
%\begin{align*}
%Q_t(d_t',G_t'\mid d_t,G_t,d_{t-1},G_{t-1})
%=
%q_d(d_t'\mid d_t,d_{t-1})\times
%\,q_G(G_t'\mid d_t',G_t,G_{t-1}).
%\end{align*}
%%
%Given a proposed state $X_t'=(d_t',G_t')$, the move is accepted according to
%the Metropolis-Hastings probability:
%%
%\begin{align*}
%\alpha_{t,\phi}(X_{t}',X_t,X_{t-1})
%=
%1\wedge
%\frac{
%\pi_{t,\phi}(X_t'\mid X_{t-1})\,
%Q_t(X_t\mid X_t',X_{t-1})
%}{
%\pi_{t,\phi}(X_t\mid X_{t-1})\,
%Q_t(X_t'\mid X_t,X_{t-1})
%}.
%\end{align*}
%Equivalently, in logarithmic form,
%\begin{align*}
%\log \alpha_{\phi}
%=
%\min\{
%0,\,
%&\phi\left[
%\log\pi(X_t'\mid X_{t-1}^{(i)},\mathbf{Y})
%-
%\log\pi(X_t\mid X_{t-1}^{(i)},\mathbf{Y})
%\right]
%+
%\log Q_t(X_t\mid X_t',X_{t-1}^{(i)}) \\
%&-
%\log Q_t(X_t'\mid X_t,X_{t-1}^{(i)})\}.
%\end{align*}
%This acceptance probability correctly accounts for both the tempered target
%distribution and the potentially asymmetric transition between the change-point
%and continuation configurations.
The overall joint proposal kernel can therefore be written as:
\begin{align*}
Q_t^{\textrm{toggle}}(d_t',G_t'\mid d_t,G_t,d_{t-1},G_{t-1})
=
q_d(d_t'\mid d_t,d_{t-1})
q_G(G_t'\mid d_t',G_t,G_{t-1}).
\end{align*}
Given a proposed state $X_t'=(d_t',G_t')$, the move is accepted according to the Metropolis-Hastings probability:
\begin{align}
\label{eq:alpha_cp}
\alpha_{t,\phi}(X_t,X_t',X_{t-1})
=
1\wedge
\frac{
\pi_{t,\phi}(X_t'\mid X_{t-1})
Q_t^{\textrm{toggle}}(X_t\mid X_t',X_{t-1})
}{
\pi_{t,\phi}(X_t\mid X_{t-1})
Q_t^{\textrm{toggle}}(X_t'\mid X_t,X_{t-1})
}.
\end{align}
The resulting Metropolis-Hastings transition kernel, including the probability of retaining the current state following rejection, is denoted by
$K_{\mathrm{cp},t,\phi}(\cdot\mid X_t,X_{t-1})$. By construction, this kernel is reversible with respect to the tempered target
$\pi_{t,\phi}(\cdot\mid X_{t-1})$.

\subsubsection{Mutation Step: Second Type}
\label{subsec:mut2}

In addition to the toggle move above, we include a second mutation kernel that leaves the duration unchanged and perturbs only the graph. The main aim is to allow the graph to explore its state space more effectively when a change point occurs. Specifically, when $d_t=1$, we propose a new graph using a kernel $q_{\mathrm{graph}}(G_t'\mid G_t)$, while for $d_t>1$ the mutation leaves the entire state unchanged. The corresponding joint proposal kernel is
\begin{align}
\label{eq:Q_graph}
Q_t^{\mathrm{graph}}(d_t',G_t'\mid d_t,G_t)
=
\begin{cases}
\delta_{1}(d_t')q_{\mathrm{graph}}(G_t'\mid G_t),
& d_t=1,\\[1mm]
\delta_{d_t}(d_t')\delta_{G_t}(G_t'),
& d_t>1.
\end{cases}
\end{align}
Thus, this move aims to improve local exploration of the graph space without changing the segment configuration. The proposed state is accepted according to the Metropolis-Hastings probability:
\begin{align}
\label{eq:alpha_graph}
\alpha_{t,\phi}^{\mathrm{graph}}(X_t,X_t',X_{t-1})
=
1\wedge
\frac{
\pi_{t,\phi}(X_t'\mid X_{t-1})
q_{\mathrm{graph}}(G_t\mid G_t')
}{
\pi_{t,\phi}(X_t\mid X_{t-1})
q_{\mathrm{graph}}(G_t'\mid G_t)
},
\qquad d_t=d_t'=1.
\end{align}
For $d_t>1$, the graph-only mutation is simply the identity transition. The resulting complete Metropolis-Hastings kernel is denoted by
$K_{\mathrm{graph},t,\phi}(\cdot\,|\,X_t)$ and is reversible with respect to
$\pi_{t,\phi}(\cdot\,|\,X_{t-1})$. For a symmetric graph proposal, such as a uniformly selected single-edge flip, the proposal probabilities cancel, and the acceptance probability reduces to the ratio of the tempered local targets.

\subsubsection{Adaptive Tempering and Resample-Move Rejuvenation}
\label{subsec:tempering_and_resample}

The two mutation kernels, $K_{\mathrm{cp},t,\phi}(\cdot\,|\,X_t,X_{t-1})$ and $K_{\mathrm{graph},t,\phi}(\cdot\,|\,X_t)$, introduced above  are successively applied at each tempering level. In particular, the change-point configuration mutation, $K_{\mathrm{cp},t,\phi}(\cdot\,|\,X_t,X_{t-1})$ is performed first, followed by the graph-only mutation, $K_{\mathrm{graph},t,\phi}(\cdot\,|\,X_t)$, though other options are also valid. Both kernels target the same distribution $\pi_{t,\phi}(\cdot\,|\,X_{t-1})$, thereby their composition leaves that distribution invariant. 

These mutation kernels are applied within a sequence of intermediate tempered
 distributions to facilitate exploration of the local posterior
while controlling for particle degeneracy. For a fixed time point $t$ and a
particle lineage with predecessor $X_{t-1,L_{t-1}}$, 
%let:
%\[
%\omega_t(X_t)
%\propto
%p(X_t\mid X_{t-1}^{(i)})
%\,p(\mathbf{Y}_{s_t:t}\mid G_t,\delta),
%\qquad s_t=t-d_t+1,
%\]
%denote the unnormalized local target distribution. 
we work with the sequence of
tempered targets
$\pi_{t,\phi_{t,l}}(X_{t,l}\,|\,X_{t-1,L_{t-1}})$ given in~(\ref{eq:pi_phi}).
%\[
%\pi_{t,\phi}(X_t \mid X_{t-1}^{(i)},\mathbf{Y})
%\propto
%p(X_t\mid X_{t-1}^{(i)})\cdot V(X_t)^{\phi_m},
%\qquad
%0=\phi_0<\phi_1<\cdots<\phi_M=1.
%\]
The initial distribution, corresponding to $\phi_{t,0}=0$, is not affected by the likelihood,
whereas $\phi_{t,L_{t}}=1$ recovers the local target. Progressively increasing
the temperature allows the particle system to move from a relatively diffuse
distribution toward the posterior target through a sequence of intermediate
distributions, with mutation steps applied at each tempering level to improve
particle diversity and local exploration. We denote here by $\pi_{t,\phi_{t,l}}(X_{t,l})$ the marginal distribution of $X_{t,l}$ given the target distribution on the extended state space defined in (\ref{eq:FK-model-extended}). 
\begin{defi}
\begin{itemize}
\item[(i)]Using the notation $K_{t,l}(X_{t,l}\,|\,X_{t,l-1},X_{t-1,L_{t-1}})$, $1\le l \le L_{t}$, to represent a mutation kernel as adopted in Subsection \ref{subsec:mut}, we henceforth define this kernel to be the composition of the two individual kernels we have already constructed, that is:
\begin{align*}
&K_{t,l}(dX_{t,l}\,|\,X_{t,l-1},X_{t-1,L_{t-1}})\\ 
= \, &\int_{X_{t,l}'}\,K_{\mathrm{cp},t,\phi_{t,l}}(dX_{t,l}\,|\,X_{t,l}',X_{t-1,L_{t-1}}) K_{\mathrm{graph},t,\phi_{t,l}}(dX'_{t,l}\,|\,X_{t,l-1}). %\vspace{-0.1cm}
%&\qquad \qquad \qquad \qquad = \int_{X_{t,l}'}\,K_{\mathrm{cp},t,\phi_{t,l}}(dX_{t,l}\,|\,X_{t,l}',X_{t-1,L_{t-1}}) K_{\mathrm{graph},t,\phi_{t,l}}(dX'_{t,l}\,|\,X_{t,l-1}). %\vspace{-0.1cm}
\end{align*}
\item[(ii)] For an algorithmic parameter $R\ge 1$, we define $K^{R}_{t,l}(dX_{t,l}\,|\,X_{t,l-1},X_{t-1,L_{t-1}})$ to be the $R$-fold composition of kernel $K_{t,l}(dX_{t,l}\,|\,X_{t,l-1},X_{t-1,L_{t-1}})$ with itself. 
\end{itemize}
\end{defi}
\noindent The $R$-fold composition allows for the practical algorithm to make use of a larger number of mutation steps at each temperature (subject to computational considerations) so that particles are given more opportunity to disperse in the state space.

Importantly, the temperature ladder (which can involve a big number of tuning parameters) is adaptively determined in a preliminary off-line step 
that makes use of a separate, one-off particle filtering procedure~\citep{jasra_asmc}.
%Specifically, we first run an auxiliary simulated trajectory and use the
%adaptive procedure described below to construct a suitable sequence of
%temperatures. 
The generated temperature ladder is subsequently fixed and used
throughout the main MCMC algorithm. Thus, during
the actual tempered mutation steps, the intermediate targets and their
corresponding mutation kernels are fixed by a pre-specified temperature
schedule and do not depend on the online evolution of the particle system. Fixing the temperatures guarantees the correctness of the overall MCMC approach -- adapting the temperatures `on-the-fly' during the implementation leads to kernels that will typically not preserve the target distribution \citep{besk:16}. 

We describe the off-line particle filtering procedure mentioned above.
%
%\paragraph{Off-Line selection of the Tempering Schedule.}
%The temperature ladder is calibrated using the auxiliary trajectory before
%performing the main posterior simulation. 
Let $\{\check{X}_{t,l-1}^{(j)}\}$
%\begin{align*}
%\{X_{t,l-1}^{(i)}, X_{t,l-1}^{(a_{t,i})}\}_{i=1}^N
%\end{align*}
be the particle system at tempering level
$\phi_{t,l-1}$, after application of resampling,  representing that distribution $\pi_{t,\phi_{t,l-1}}(\cdot)$. Each particle is mutated via the sampling step:
\begin{align*}
X_{t,l}^{(j)}\sim K_{t,l}(X_{t,l}\,|\,X_{t,l-1}^{(j)},X_{t-1,L_{t-1}}^{a_{t-1}^{(j)}}).
\end{align*}
Here, $a_{t-1}^{(j)}$ is the ancestor of particle $X_{t,l}^{(i)}$ at time $t-1$ and at the $L_{t-1}$ tempering step.
At this point, the particle population $\{X_{t,l}^{(i)}\}$ still represents $\pi_{t,\phi_{t,l-1}}(\cdot)$.
We  obtain the next temperature $\phi_{t,l}$ via the following procedure: 
\begin{itemize}
\item Consider the un-normalised importance sampling weights: 
\begin{align*}
W_{t,l}^{(j)}(\phi)
=
V_t(X_{t,l}^{(j)})^{\phi-\phi_{t,l-1}}, \quad 1\le j\le N.
%\exp\!\left[
%(\phi-\phi_{m-1})
%\log \omega_t\!\left(X_t^{(i,m-1)}\right)
%\right].
\end{align*}
\item The associated effective sample size (ESS) writes as: 
\begin{align*}
\operatorname{ESS}_{t,l}(\phi)
=
\frac{\big\{\sum_{j=1}^N
W_{t,l}^{(j)}(\phi)\big\}^2}
{\sum_{j=1}^N
\big\{W_{t,l}^{(j)}(\phi)\big\}^2}\in [1,N].
\end{align*}
\item Given a prescribed threshold
$\tau_{\mathrm{ESS}}\in(0,1)$, the next tempering level $\phi_{t,l}$ is selected
adaptively as:
\begin{align*}
\phi_{t,l}
=
\sup\left\{
\phi\in[\phi_{t,l-1},1]:
\operatorname{ESS}(\phi)\geq \tau_{\mathrm{ESS}}N
\right\}.
\end{align*}
\end{itemize}
%For a candidate
%temperature $\phi\in[\phi_{t,l-1},1]$, giving rise to the  target law $\pi_{t,\phi}(X_{t,l}\,|\,X_{t-1,L_{t-1}})$,
%importance
%ratio is:
%\[
%\rho_i^{(m)}(\phi)
%=
%\frac{
%V\!\left(X_t^{(i,m-1)}\right)^\phi
%}{
%V\!\left(X_t^{(i,m-1)}\right)^{\phi_{m-1}}
%}
%=
%\exp\!\left[
%(\phi-\phi_{m-1})
%\log \omega_t\!\left(X_t^{(i,m-1)}\right)
%\right].
%\]
%The associated normalized incremental weights are:
%\[
%\bar\rho_i^{(m)}(\phi)
%=
%\frac{\rho_i^{(m)}(\phi)}
%{\sum_{j=1}^N \rho_j^{(m)}(\phi)},
%\]
%which induce the effective sample size (ESS):
%\[
%\operatorname{ESS}(\phi)
%=
%\frac{1}
%{\sum_{i=1}^N
%\left(\bar\rho_i^{(m)}(\phi)\right)^2}.
%\]
The weighted particle population $\{X_{t,l}^{(j)}, W_{t,l}^{(j)}(\phi_{t,l})\}_{j=1}^{N}$ will now represent the distribution $\pi_{t,\phi_{t,l}}(\cdot)$.
Temperature $\phi_{t,l}$ is chosen as the largest possible value that maintains
the ESS above the prescribed threshold. It can be found very fast via the simple bisection method. The
procedure is repeated until the final temperature $\phi_{t,L_t}=1$ is reached. The
resulting sequence $\{\phi_{t,l}\}_{l=0}^{L_t}$ is then retained as a fixed
temperature ladder for the MCMC algorithm.

Given the constructed sequence of temperatures, $\{\{\phi_{t,l}\}_{l=0}^{L_t}\}_{t=1}^{T}$, Algorithm \ref{alg:tempered_mutation} provides the pseudocode for the implementation of all mutation steps at a given time instance $t$, in a CSMC context so that one particle is pinned at a reference trajectory.

\begin{algorithm}[!h]
\caption{Time-Specific Fixed-Ladder Tempered Mutation}
\label{alg:tempered_mutation}
\KwIn{Equally weighted particles 
$\{X_{t-1,L_{t-1}}^{(j)}\}_{j=1}^{N}$; %with predecessor indices
%$\{a_t^{(i)}\}_{i=1}^{N}$; 
fixed ladder
$0=\phi_{t,0}<\cdots<\phi_{t,L_t}=1$;
reference trajectory $X_{t-1,L_{t-1}}^{(1)}$,
$\{X_{t,l}^{\mathrm{ref}}\}_{l=0}^{L_t}$.\vspace{0.1cm}}
\KwOut{Equally weighted rejuvenated particles
$\{X_{t,L_t}^{(j)}\}_{j=1}^{N}$.\vspace{0.1cm}}

\BlankLine
%\tcp{Initialize the conditional reference particle}
%Set $X_{t-1,L_{t}}^{(1)}=X_{t,0}^{\mathrm{ref}}$ and $a_t^{(N)}=N$\;
%\For{$\ell=1$ \vspace{0.2cm}}{
%
%Fix first particle at $X_{t,1}^{(1)}=X_{t,1}^{\textrm{ref}}=(d_{t,1}^{\text{ref}}, G_{t,1}^{\text{ref}})$ \vspace{0.1cm} \;
%For $j\neq 1$, sample $X_{t,1}^{(j)}\sim P_t(X_{t,1}^{(j)}|X_{t-1,L_{t-1}}^{(j)})$\vspace{0.1cm} \;
%
%Compute the particle weights: $W_{t,1}^{(j)} = V_{t}(X_{t,1}^{(j)})$ \vspace{0.1cm} \; 
%Normalise weights: $w_{t,1}^{(j)} = W_{t,1}^{(j)}\big/ \sum_{k=1}^{K}W_{t,1}^{(k)}$ \vspace{0.2cm} \;
%}
%\vspace{0.2cm}

\For{$\ell=1,\ldots,L_t$ \vspace{0.2cm}}{

    Fix first particle at $X_{t,l}^{(1)} = X_{t,l}^{\text{ref}} = (d_{t,l}^{\text{ref}}, G_{t,l}^{\text{ref}})$ \; \vspace{0.1cm}
            
     Fix first ancestor index at 
     $a_{t,l-1}^{(1)}=1$  \;\vspace{0.1cm}

     If $l>1$, for $j \neq 1$, sample ancestor indices $a_{t,l-1}^{(j)} \sim \text{Multinomial}(w_{t,l-1}^{(1:N)})$\;\vspace{0.1cm}

     Else if $l=1$, for $j \neq 1$, set $a_{t,l-1}^{(j)} = j$\;\vspace{0.01cm}
       %     For $j \neq 1$, sample $X_t^{(j)} = (d_t^{(j)}, G_t^{(j)}) \sim P_t(X_t \,|\,X_{t-1}^{(a_{t-1}^{(j)})})$\; \vspace{0.1cm}

        %    Compute the particle weights: $W_{t}^{(j)} = V_{t}(X_t^{(j)})$\;\vspace{0.1cm}
            
         %   Normalize weights: $w_{t}^{(j)} = W_t^{(j)} \big/ \sum_{k=1}^{N} W_{t}^{(k)}$\;\vspace{0.2cm}

    For $j\neq 1$, 
    sample $X_{t,l}^{(j)} = (d_t^{(j)}, G_t^{(j)}) \sim K_{t,l}(X_{t,l} \,|\,X_{t,l-1}^{(a_{t,l-1}^{(j)})}, X_{t-1,L_{t-1}}^{(a_{t,l-1}^{(j)})})$ \vspace{0.1cm}\; 

    Compute the particle weights: $W_{t,l}^{(j)} = V_{t,l}(X_t^{(j)})^{\phi_{t,l}-\phi_{t,l-1}}$\;\vspace{0.1cm}

    Normalise weights: $w_{t}^{(j)} = W_t^{(j)} \big/ \sum_{k=1}^{N} W_{t}^{(k)}$\;\vspace{0.2cm}
    %\For{$i=1,\ldots,N-1$}{
        %apply $K_{\mathrm{cp}}$ and  $K_{\mathrm{graph}}$
        %to $X_{t,\ell-1}^{(i)}$, targeting
        %$\pi_{t,\phi_{t,\ell-1}}
        %(\cdot\mid X_{t-1,L_{t-1}}^{a_t^{(i)}})$,
        %and denote the result by $X_{t,\ell}^{(i)}$\;
    %}
}
\vspace{0.2cm}
    %\tcp{Retain the reference particle}
    %Set $X_{t,\ell}^{(N)}=X_{t,\ell}^{\mathrm{ref}}$
    %and $a_t^{(N)}=N$\;

    %\tcp{Incremental weighting}
    %Compute
    %\[
    %w_{t,\ell}^{(i)}
    %=
    %V_t(X_{t,\ell}^{(i)})^{
    %\phi_{t,\ell}-\phi_{t,\ell-1}},
    %\qquad i=1,\ldots,N,
    %\]
    %and normalize to obtain $\bar w_{t,\ell}^{(i)}$\;

    %\tcp{Conditional resampling}
    For $j \neq 1$, sample ancestor indices $a_{t,L_{t}}^{(j)} \sim \text{Multinomial}(w_{t,L_t}^{(1:N)})$\;\vspace{0.05cm}

    For $j \neq 1$, set  $X_{t,L_{t}}^{(j)}
    = X_{t,L_t}^{(a_{t,L_t}^{(j)})}$ \vspace{0.2cm}\;

    %\[
    %X_{t,\ell-1}^{(j)}
    %\leftarrow X_{t,\ell}^{(A_i^{(t,\ell)})},
    %\qquad
    %a_t^{(i)}
    %\leftarrow a_t^{(A_i^{(t,\ell)})},
    %\quad i=1,\ldots,N,
    %\]
    %and reset weights to $1/N$\;

\Return{$\{X_{t,L_t}^{(j)}\}_{j=1}^{N}$}\;
\end{algorithm}

\subsection{Metropolis-Hastings Relocation of Change-Points}

%While the tempered toggle and graph-only mutation kernels described above
%improve local exploration of the state space, they modify the state only at a
%fixed time point. Such local moves may nevertheless mix slowly when a
%change point has been identified but its posterior location is uncertain
%within a neighboring region. 

%We have found it useful to supplement the particle-based
%updates described in Subsection \ref{subsec:csmc}  with a standard-type Metropolis-Hastings relocation move that preserves the number
%of change points but locally shifts an existing change point to a nearby time
%index.
%%Unlike the local mutation kernels, the relocation move operates on the complete
%%trajectory. 
%Moving a change point modifies the duration variables and the
%allocation of observations over two adjacent segment,  hence
%affects multiple states of the latent signal. %The move is therefore performed as
%%an additional trajectory rejuvenation step after the CSMC
%%update. %and backward sampling, 
%%rather than within the forward particle
%%propagation. 
%The relocation move does not consider temperatures but simply targets directly the posterior distribution $p(X_{1:T}|Y_{1:T})$.
%at $\phi=1$ and hence targets the exact joint posterior distribution. 
%This
%also distinguishes it from the fixed %temperature ladder used for the
%forward-pass tempered mutation; extending the relocation move to a separate
%tempered scheme would require the construction of an appropriate block-level
%tempering schedule.
We have found it useful to supplement the tempered CSMC
updates described in Subsection \ref{subsec: csmc} with a
standard-type Metropolis-Hastings relocation move that preserves
the number of change points but locally shifts an existing change
point to a nearby time index.
Moving a change point modifies the duration variables and the
allocation of observations over two adjacent segments, hence
affects multiple states of the latent signal.
The relocation move is applied to the complete trajectory
sampled by the CSMC update and does not involve the
intermediate tempering steps. It simply targets directly the
original posterior distribution $p(X_{1:T}\mid Y_{1:T})$.

Assume that the current latent trajectory $X_{1:T}$ contains the change points:
\begin{align*}
1=\tau_0<\tau_1<\cdots<\tau_\kappa < T.
\end{align*}
%where $\tau_0=1$ denotes the mandatory initial segment boundary and
%$\tau_1,\ldots,\tau_K$ are the movable change points. 
If $\kappa=0$, no relocation
move is performed and the next state of the Metropolis-Hastings chain is the same as the current one. Otherwise, we select an index
$\ell\in\{1,\ldots,\kappa\}$ and denote:
\begin{align*}
\tau=\tau_\ell,\qquad
\tau_-=\tau_{\ell-1},\qquad
\tau_+=\tau_{\ell+1},
\end{align*}
with $\tau_{\kappa+1}\equiv T$.
Let $G^-$ and $G^+$ denote the graphs associated with the segments immediately
to the left and right of $\tau$, respectively. Thus, within the block of interest,
the current trajectory is represented by the latent states:
\begin{align*}
X_u=
\begin{cases}
(u-\tau_-+1,G^-), & \tau_-<u<\tau,\\
(u-\tau+1,G^+), & \tau\leq u<\tau_+.
\end{cases}
\end{align*}
In particular, $X_\tau=(1,G^+)$ marks the beginning of the right-hand segment.
For a prescribed relocation radius $h\geq1$, we define the admissible neighborhood of
$\tau$ as:
\begin{align*}
\mathcal{N}_h(\tau;\tau_-,\tau_+)
=
\big\{
u\in\mathbb{Z}:
\max(\tau_-+1,\tau-h)
\leq u\leq
\min(\tau_+-1,\tau+h)
\big\},
\end{align*}
so that the support of the proposal is:
\begin{align*}
\mathcal{N}_h^\star(\tau;\tau_-,\tau_+)
=
\mathcal{N}_h(\tau;\tau_-,\tau_+)\setminus\{\tau\}.
\end{align*}
This construction ensures that the proposed boundary will remain strictly between
its neighboring change points. % and preserves both adjacent segments. 
%If the
%admissible proposal set is empty, the relocation move is skipped. 
A proposed new location is then generated according to:
\begin{align*}
\tau'
\sim
q_\ell^{\mathrm{nbr}}
(\cdot\mid\tau,\tau_-,\tau_+,h),
\qquad
\tau'\in
\mathcal{N}_h^\star(\tau;\tau_-,\tau_+).
\end{align*}
For example, a truncated symmetric random-walk proposal may be defined as:
\begin{align*}
q_\ell^{\mathrm{nbr}}(\tau'\mid\tau,\tau_-,\tau_+,h)
=
\frac{\kappa_h(\tau'-\tau)}
{\displaystyle\sum_{v\in\mathcal{N}_h^\star(\tau;\tau_-,\tau_+)}
\kappa_h(v-\tau)},
\end{align*}
where $\kappa_h(r)=\kappa_h(-r)>0$ for $|r|\leq h$. A uniform distribution over
the admissible neighborhood is obtained by setting $\kappa_h(r)\equiv1$.
Conditionally on $\tau'$, the two neighboring graph configurations remain fixed,
and only the boundary between the corresponding segments is relocated. The
proposed latent states within the affected block are therefore:
\begin{align*}
X_u'=
\begin{cases}
(u-\tau_-+1,G^-), & \tau_-<u<\tau',\\
(u-\tau'+1,G^+), & \tau'\leq u<\tau_+,
\end{cases}
\end{align*}
with all states outside this block left unchanged. 
%Hence, the move preserves
%both the number of change points and the associated graph sequence, while
%reallocating the observations between the two adjacent segments.

To construct the acceptance probability, let:
\begin{align*}
L_{a:b}(G)
 = 
p(Y_{a:b}\mid G_{t}=G;\,a\le t\le b)\equiv  \prod_{t=a}^{b} V_t(X_t),
\qquad a\leq b,
\end{align*}
denote the likelihood of the observations from time $a$ to $b$ under graph
$G$. Recall from Remark \ref{rmk:simplifyV} that the product of the $V$-terms simplifies when no change points are involved within the period under consideration.  Conditionally on $\tau_-$, $\tau_+$, $G^-$, and $G^+$, the dependence of the
posterior density on the boundary location, $\tau$ or $\tau'$, is entirely determined by the
contributions of two relevant adjacent segments. 
%Indeed, the transition
%contributions are invariant to the proposed boundary location: every admissible
%relocation contains the same number of continuation transitions and one
%change-point transition, while the %transition between $G^-$ and $G^+$ remains
%unchanged. 
Thus, up to a multiplicative constant independent of
$\tau$, the relevant block target is:
\begin{align*}
&\mathrm{Pr}\,\big(\tau,X_{(\tau_-+1):\tau}, X_{\tau:(\tau_+-1)}\,|\,X_{\tau_-},X_{\tau_+},Y_{(\tau_-+1):(\tau_+-1)}\big) \nonumber \\[0.2cm]  
\propto\,\, &\Big\{\prod_{t=\tau_-}^{\tau-2} \big(1-\rho_{t+1}(X_t)\big)\Big\} \cdot \rho_{\tau}(X_{\tau-1}) \cdot p_{\mathrm{cp},\tau}(G^+|G^-) \nonumber \\ 
%& \qquad \qquad\qquad  
&\cdot \Big\{\prod_{t=\tau}^{\tau_+-2}\big(1-\rho_{t+1}(X_t)\big)\Big\}\cdot \rho_{\tau_+}(X_{\tau_+-1})  \cdot L_{(\tau_-+1):(\tau-1)}(G^-) \cdot 
%&\qquad  \propto\,\, \Big\{\prod_{t=\tau_-}^{\tau-2} \big(1-\rho_{t+1}(X_t)\big)\Big\} \cdot \rho_{\tau}(X_{\tau-1}) \cdot p_{\mathrm{cp},\tau}(G^+|G^-) \nonumber \\ 
%& \qquad \qquad\qquad  
%\cdot \Big\{\prod_{t=\tau}^{\tau_+-2}\big(1-\rho_{t+1}(X_t)\big)\Big\}\cdot \rho_{\tau_+}(X_{\tau_+-1})  \cdot L_{(\tau_-+1):(\tau-1)}(G^-) \cdot 
L_{\tau:(\tau_+-1)}(G^+).
\end{align*}
%\begin{equation*}
%\Omega_j(\tau)
%\propto
%L_{\tau_-:\tau-1}(G^-)
%L_{\tau:\tau_+-1}(G^+).
%\end{equation*}
%
The proposed boundary $\tau'$ is therefore accepted with the
Metropolis-Hastings probability:
\begin{align*}
&\alpha_\ell^{\mathrm{nbr}}(\tau,\tau')
\\[0.1cm] 
%&\qquad =
= \, &
1\wedge
\frac{
\mathrm{Pr}\,\big(\tau',X_{(\tau_-+1):\tau'}, X_{\tau':(\tau_+-1)}\,|\,X_{\tau_-},X_{\tau_+},Y_{(\tau_-+1):(\tau_+-1)}\big)\,
q_j^{\mathrm{nbr}}(\tau\mid\tau',\tau_-,\tau_+,h)
}{
\mathrm{Pr}\,\big(\tau,X_{(\tau_-+1):\tau}, X_{\tau:(\tau_+-1)}\,|\,X_{\tau_-},X_{\tau_+},Y_{(\tau_-+1):(\tau_+-1)}\big)\,
q_j^{\mathrm{nbr}}(\tau'\mid\tau,\tau_-,\tau_+,h)
}.
\end{align*}

We denote the overall Markovian transition by:
\begin{align*}
K_{\textrm{rel}}(dX'_{1:T}\,|\,dX_{1:T},\ell,h),
\end{align*}
where $X'_{1:T}$ denotes the next state in one Markovian step.
The relocation kernel provides a complementary mechanism for
exploring posterior uncertainty in change-point locations. By
moving an existing boundary while preserving the number of
change points and the neighboring graph configurations, the move
can traverse locally similar segmentation configurations that
may be difficult to reach with the tempered CSMC
updates alone.

\subsection{The complete MCMC Algorithm for DGMMs}

Algorithm \ref{alg:pg_tempered_relocation} provides a pseudocode for the complete MCMC algorithm we have developed for DGGMs. \vspace{0.2cm}

\begin{algorithm}[H]
%\small
\caption{Full MCMC Combining Particle-Based CSMC and Standard M-H}
\label{alg:pg_tempered_relocation}
\KwIn{
Data $Y_{1:T}$; no of particles $N$; MCMC
iterations $I$; no of mutation steps~$R$; fixed temperature ladders
$\{0=\phi_{t,0}<\cdots<\phi_{t,L_t}=1\}_{t=1}^{T}$;
initial reference trajectory $X_{1:T}^{\mathrm{ref}}$.\vspace{0.1cm}
}
\KwOut{
Markov chain $\{X_{1:T}^{(i)}\}_{i=1}^{I}$ targeting the 
posterior $p(X_{1:T}\,|\,Y_{1:T})$. \vspace{0.2cm}
}

\BlankLine
\For{$i=1$ \KwTo $I$\vspace{0.2cm}}{

    \tcp{\textbf{Gibbs step to obtain reference $\{\{X_{t,l}^{\mathrm{ref}}\}_{l=1}^{L_t}\}_{t=1}^{T}$} on extended space}\vspace{0.1cm}
    \For{$t=1$ \KwTo $T$ \vspace{0.2cm}}{
        Set $X_{t,L_t}^{\mathrm{ref}}=X_t^{\mathrm{ref}}$\; \vspace{0.2cm}
        \For{$l=L_t$ \KwTo $1$\vspace{0.2cm}}{
            Sample
            $X_{t,l-1}^{\mathrm{ref}}
            \sim K_{t,l}(\cdot\,|\,
            X_{t,l}^{\mathrm{ref}},X_{t-1}^{\mathrm{ref}})$\; \vspace{0.2cm} 
        }
        \vspace{0.2cm}
    }
    \vspace{0.2cm}
    \BlankLine
    \tcp{\textbf{CSMC with tempered mutations}}\vspace{0.1cm}
    \For{$t=1$ \KwTo $T$\vspace{0.2cm}}{

        \For{$l=1$ \KwTo $L_t$\vspace{0.2cm}}{

            Fix first particle at $X_{t,l}^{(1)} = X^{\mathrm{ref}}_{t,l}$ \;\vspace{0.1cm}

            Fix first ancestor index at $a_{t,l-1}^{(1)}=1$ \;\vspace{0.1cm}

            If $l>1$, for $j \neq 1$, sample ancestor indices $a_{t,l-1}^{(j)} \sim \text{Multinomial}(w_{t,l-1}^{(1:N)})$\;\vspace{0.1cm}

            Else if $l=1$, for $j \neq 1$, set $a_{t,l-1}^{(j)}=j$\;\vspace{0.03cm}
    
            For $j\neq 1$, 
            sample $X_{t,l}^{(j)} = (d_t^{(j)}, G_t^{(j)}) \sim K_{t,l}^{R}\big(X_{t,l} \,|\,X_{t,l-1}^{(a_{t,l-1}^{(j)})}, X_{t-1,L_{t-1}}^{(a_{t,l-1}^{(j)})}\big)$ \vspace{0.1cm}\; 

            Compute the particle weights: $W_{t,l}^{(j)} = V_{t,l}(X_t^{(j)})^{\phi_{t,l}-\phi_{t,l-1}}$\;\vspace{0.1cm}

             Normalise weights: $w_{t}^{(j)} = W_t^{(j)} \big/ \sum_{k=1}^{N} W_{t}^{(k)}$\;\vspace{0.2cm}
            
           }
           \vspace{0.2cm}
        }
        \vspace{0.2cm}
        
    \BlankLine
    \tcp{\textbf{Reference path on original space}}\vspace{0.1cm}
    Sample $b_T \sim \text{Multinomial}(w_{T,L_T}^{(1:N)})$\;\vspace{0.2cm}
    
    \For{$l=1$ \KwTo $L_t$\vspace{0.2cm}}{
    
    Set $b_{t-1}=a_{t,L_t}^{(b_t)}$\;\vspace{0.1cm}
    Set
    $
    X_{1:T}^{\star}
    =
    \big(
    X_{1,L_1}^{(b_1)},\ldots,
    X_{T,L_T}^{(b_T)}
    \big).
    $
    }
    \vspace{0.2cm}
    \BlankLine
    \tcp{\textbf{M-H change-point relocation}}\vspace{0.1cm}
    
    Sample $X_{1:T}^{(i)}\sim K_{\mathrm{rel}}(\cdot\,|\,X_{1:T}^{\star},\ell,h)$ \vspace{0.1cm}\;

    Set $X_{1:T}^{\mathrm{ref}}\leftarrow X_{1:T}^{(i)}$\;
    }
\end{algorithm}

% Begin numerical.tex
\section{Numerical Experiments}
\subsection{Results on Simulated Data}
\label{subsec: simulation}
\begin{figure}[ht!]
		\centering
		\includegraphics[width=1\linewidth]{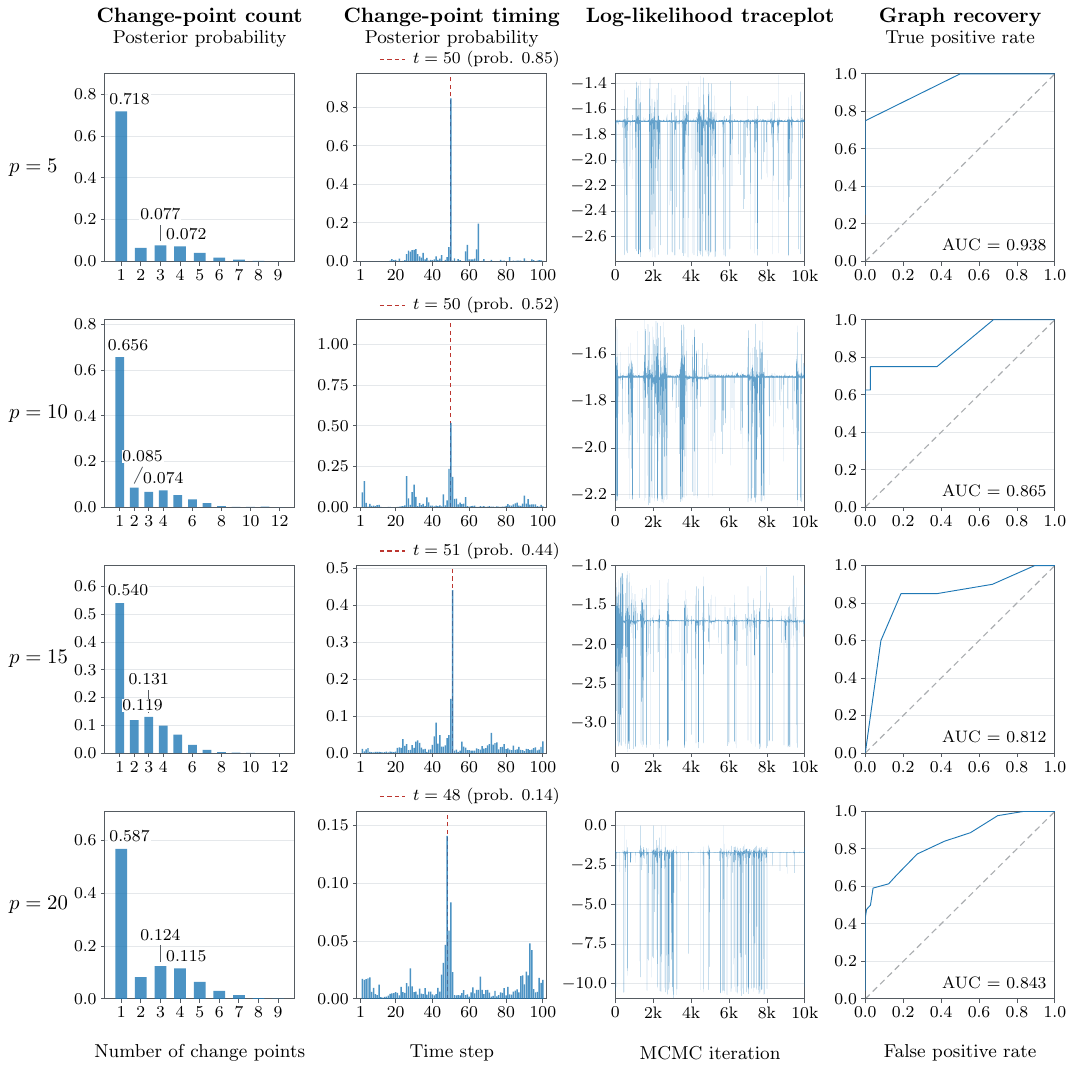}
\caption{Simulation results for dynamic Gaussian graphical models with $p\in\{5,10,15,20\}$ nodes and a true change point at $t=50$. Rows correspond to increasing graph dimensions from top to bottom. Columns show, from left to right, the posterior distribution of the number of change points, marginal posterior probabilities of a change point at each time point, trajectory weight traces across Monte Carlo iterations, and ROC curves for graph estimation in the post-change regime.}
\label{fig:results_simu_data}
\end{figure}

We first evaluate the proposed algorithm on simulated data from the DGGM described in Section~\ref{sec: DGGM}. 
The experiments are designed to assess the algorithm's ability to recover the underlying change-point structure and to examine the stability of the posterior exploration under the developed algorithm across different graph dimensions. 
We consider graphs with number of nodes $p\in\{5,10,15,20\}$.
The experiments presented in Figure~\ref{fig:results_simu_data} focus on a single change-point setting, 
with an observation horizon of $T=100$ and the true change point located at $t(=\tau_1)=50$. 
Additional simulation experiments involving multiple change points are reported in Appendix~\ref{app: simu_data_results}. 
Figure~\ref{fig:results_simu_data} summarizes the results for the four values of $p$, with each row corresponding to a different graph dimension. The first column displays the posterior distribution of the number of change points. 
The second column presents the estimated marginal posterior probabilities of having a change point at each time instance.
Across all four settings, the posterior probability profile exhibits
a clear peak at the true change point $t=50$, indicating that the
proposed algorithm successfully identifies the location of the
underlying structural transition. The results suggest that the good
change-point recovery performance is maintained as the number of graph
nodes increases from $5$ to $20$.
The third column examines the mixing behavior of the algorithm by
plotting the log-likelihood $\log p(Y_{1:T}|X_{1:T})$ associated with the sampled trajectories of $X_{1:T}$
against the Monte Carlo iteration index for $X_{1:T}$. The trace-plot exhibits sustained
fluctuations throughout the sampling run, without persistent
stagnation that would be indicative of slow mixing.
%This behavior provides a qualitative diagnostic of posterior
%exploration and complements the change-point recovery results.
The fourth column presents ROC curves for graph recovery in the post-change-point period, assessing the algorithm's ability to recover the underlying graph structure following the detected change points. 
%These curves provide a complementary evaluation of graph estimation accuracy by characterizing the trade-off between true positive and false positive rates across different edge-selection thresholds. 
Taken together, the four sets of diagnostics provide complementary evidence concerning change-point localization, 
posterior exploration, and the recovery of the underlying graphical structure.
Additional simulation settings and detailed change-point recovery results are reported in Appendix~\ref{app: simu_data_results}.

In addition, we investigate the computational efficiency and scalability of the proposed algorithm through a comparison of implementations with and without caching of $G$-Wishart normalizing constants (i.e.~`with caching' corresponds to the case when for each visited graph, the estimated normalising constants of the $G$-Wishart distribution are stored and re-used when the MCMC algorithm returns to a given graph). 
The results demonstrate substantial computational savings from caching as the graph dimension increases, 
with speedups reaching approximately $13.7$ and $34.6$ times at $p=40$ and $p=50$, respectively. 
These improvements primarily arise from reducing the computational cost of graph-dependent reference mutations, 
while preserving the statistical validity of the underlying inference procedure. 
A detailed computational complexity analysis, 
including runtime comparisons across graph dimensions and experimental repetitions, 
is provided in Appendix~\ref{app: computational_complexity}.

\subsection{Results on Real Data: Industry Returns During COVID-19 Pandemic}
\label{subsec: real_data}

We next apply the proposed model and inference algorithm to weekly logarithmic returns
from nine U.S. industry portfolios over the period of January 2019--December
2021, comprising $T=157$ observations. This dataset spans the COVID-19
pandemic and was previously studied by \cite{10.1214/23-AOAS1801} to investigate changes in the
conditional dependence structure of the U.S. stock market. 

To summarize posterior inference, let
$\mathcal{C}^{(i)}$ denote the set of change-point locations in the
$i$-th sampled trajectory, and let
$\kappa^{(i)}=|\mathcal{C}^{(i)}|$ be the corresponding cardinality, for
$i=1,\ldots,I$, where $I$ is the number of retained MCMC samples after burn-in.
The posterior of $\kappa$ is estimated
by $\widehat{\Pr}(\kappa=k\mid Y_{1:T})
=\frac{1}{I}\sum_{i=1}^{I}
\indicator_{\kappa^{(i)}=k}$. 
The posterior probability of having a change point at a given time $t$
is estimated by
$\widehat{\pi}_t
=\frac{1}{I}\sum_{i=1}^{I}
\indicator_{t\in\mathcal{C}^{(i)}}$.
The sum of these marginal probabilities  over all admissible time points equals
the estimated posterior expected number of change points. 
For
a particular configuration
$\boldsymbol{c}=(c_1,\ldots,c_k)$ containing exactly $k$ change points,
we estimate its conditional posterior probability given $\kappa=k$ by:
$$\widehat{\Pr}(\indicator_{\mathcal{C}=\boldsymbol{c}}
\mid \kappa=k,Y_{1:T})
=
\frac{
\sum_{i=1}^{I}
\indicator\{\mathcal{C}^{(i)}=\boldsymbol{c}\}
}{
\sum_{i=1}^{I}
\indicator\{\kappa^{(i)}=k\}
}$$
provided that the denominator is positive. 

\begin{figure}[!htbp]
\centering
\includegraphics[width=1\linewidth]{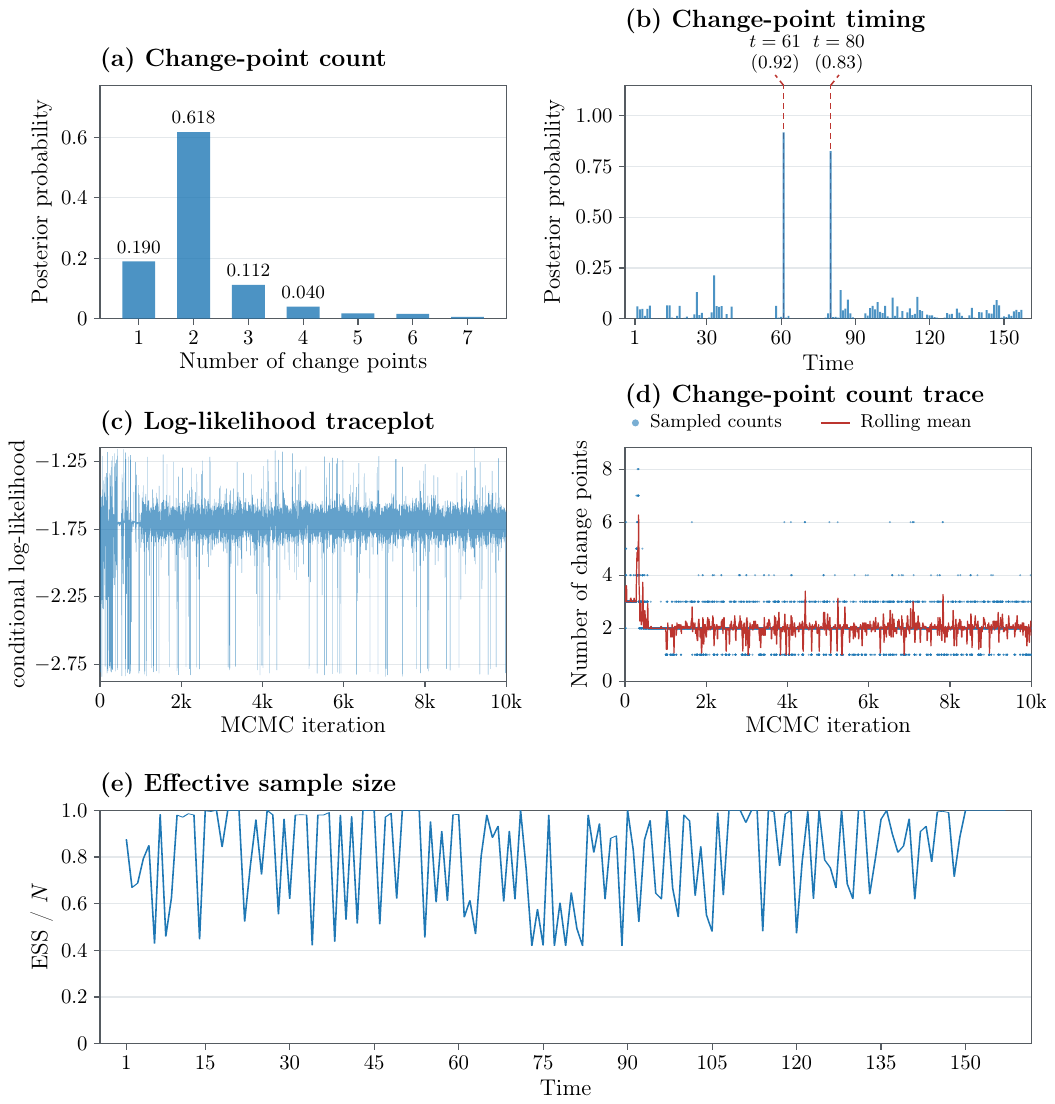}
\caption{Posterior inference and sampling diagnostics for the DGGM fitted to weekly 
log-returns of nine U.S. industry portfolios from January 2019 to December 2021 ($T=157$, $p=9$). The five panels, arranged across three rows, show: (a) the posterior distribution of the number of change points; (b) marginal posterior probabilities of a change point at each time point; (c) log-likelihood trace-plot across MCMC iterations; (d) the number of change points in sampled trajectories, together with its rolling mean; and (e) the ESS, expressed as a fraction of the total number of particles, averaged over all sampled trajectories at each time point.}
\label{fig: real_cpd}
\end{figure}

Figure~\ref{fig: real_cpd} summarizes the posterior inference and related computational diagnostics. 
The first panel displays the posterior
distribution of the number of change points. 
The second panel shows the estimated marginal posterior
probability of a change point at each time point. The profile exhibits
a pronounced peak at $t=61$, together with substantial posterior
support for $t=80$. These locations are broadly consistent with the
principal structural transitions reported by \cite{10.1214/23-AOAS1801}, 
with their model identifying change points of highest posterior at $t=61$ and $t=79$. The third panel displays the
trace-plot of the log-likelihood samples. 
The fourth
panel shows the trace-plot for the sampled number of change-points %sampled at each iteration,
together with a rolling mean. The sampled trajectories visit
configurations with different numbers of change points, including
configurations with as many as eight change points, while the rolling mean fluctuates
around a region associated with a relatively compact
segmentation. 
%This provides a complementary view of how the 5algorithm
%explores uncertainty in the number of structural changes. 
The fifth panel reports the ESS for the particle filter part of the overall algorithm. 
%defined as the ESS divided by the number of particles, over the time index of the particle trajectories. 
This quantity provides a diagnostic for particle degeneracy, and in this case the filter appears to be quite effective.

\begin{figure}[!h]
\begin{subfigure}{.32\textwidth}
\centering
\includegraphics[width=0.9\linewidth]{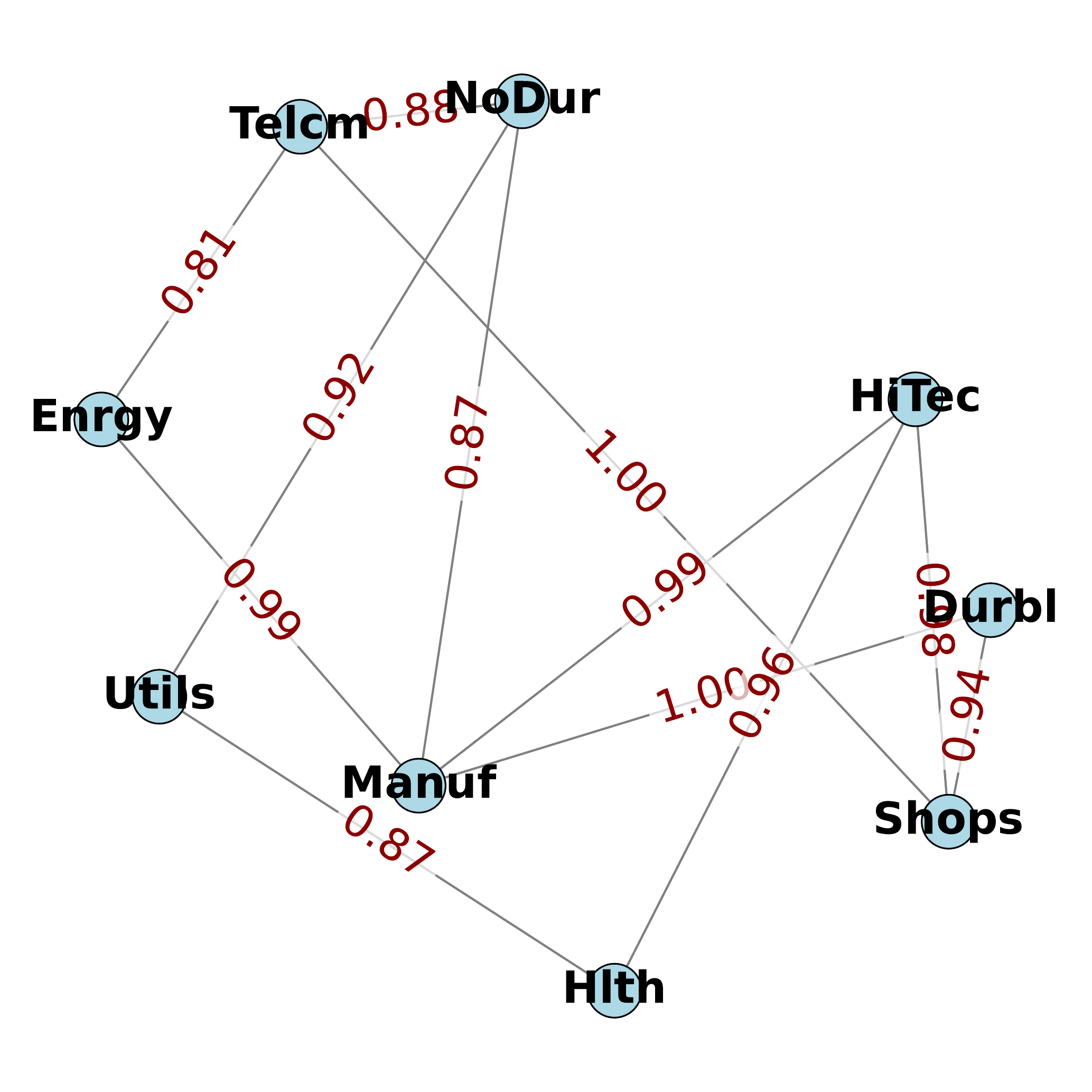}
\caption{Graph of Segment $1$.}
\label{fig: graph_seg_1}
\end{subfigure}
\begin{subfigure}{.32\textwidth}
\centering
\includegraphics[width=0.9\linewidth]{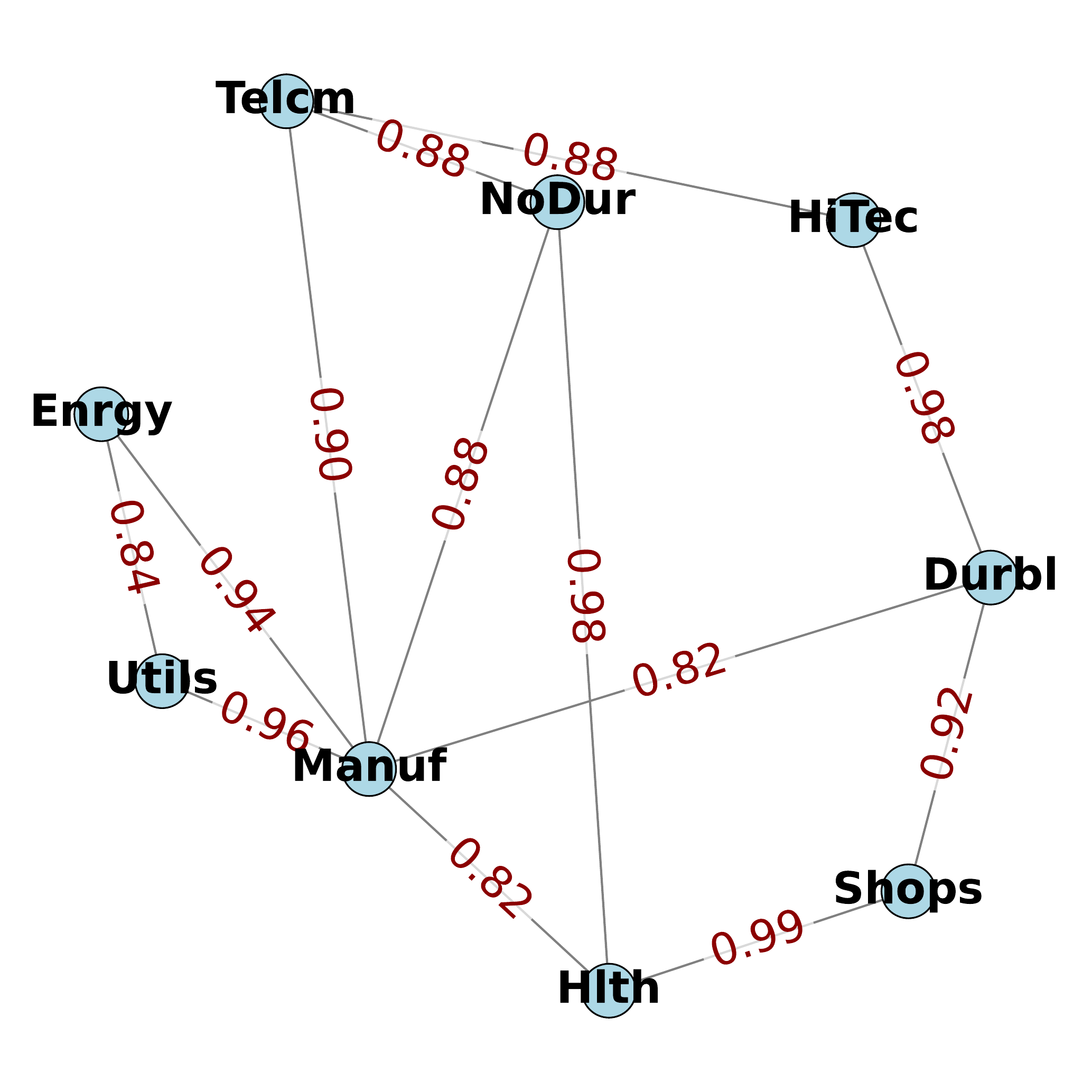}
\caption{Graph of Segment $2$.}
\label{fig: graph_seg_2}
\end{subfigure}
\begin{subfigure}{.32\textwidth}
\centering
\includegraphics[width=0.9\linewidth]{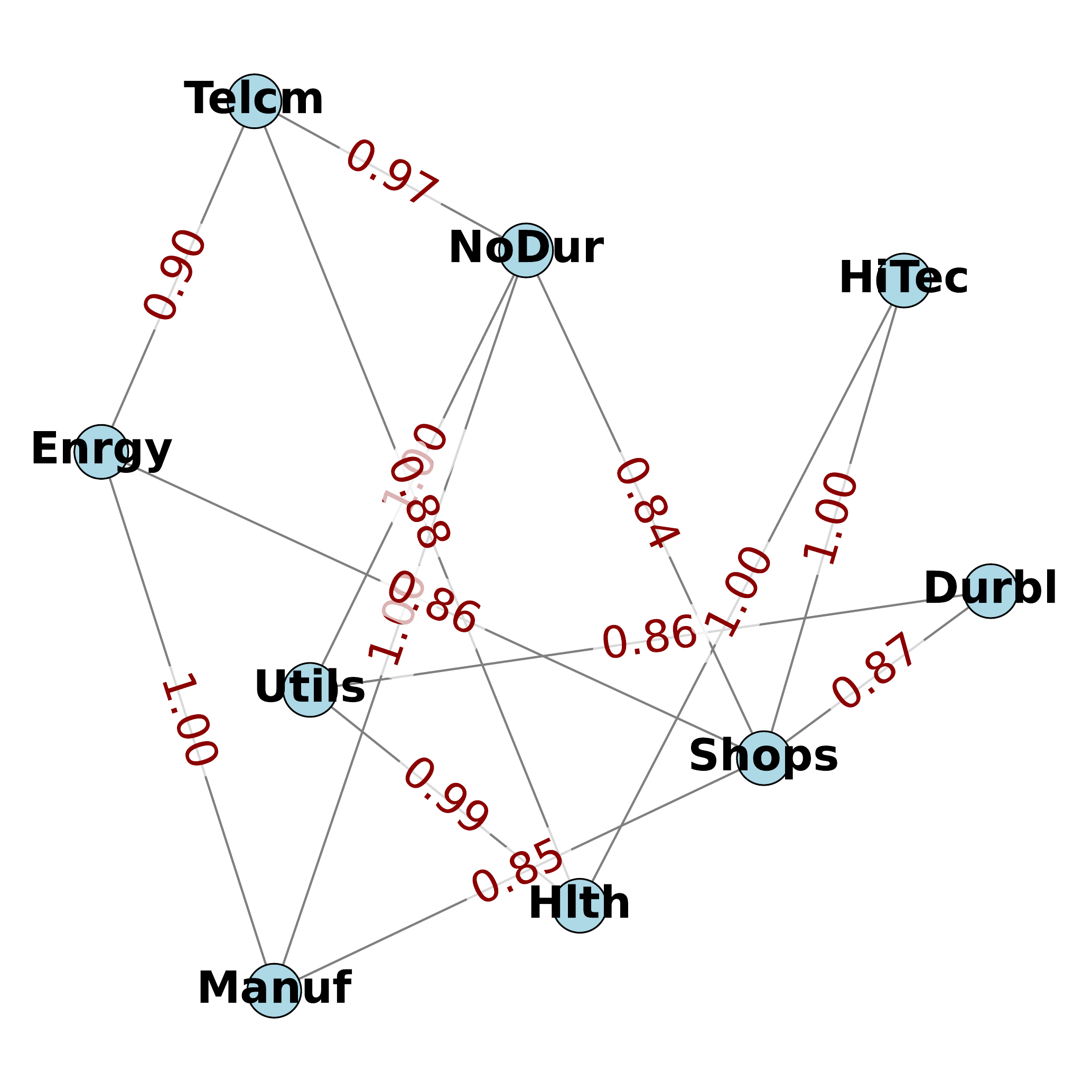}
\caption{Graph of Segment $3$.}
\label{fig: graph_seg_3}
\end{subfigure}
\caption{Estimated underlying graphs for the U.S.~industry portfolio returns ($T=157$, $p=9$) across three regimes separated by change points at $t=61$ and $t=80$. Panels from left to right correspond to intervals $[1,60]$, $[61,79]$, and $[80,157]$, respectively.}
\label{fig: real_cpd_graph}
\end{figure}

We further examine the estimated underlying graphs across the main three temporal regimes we identified. % to investigate how the conditional dependence structure among industry returns evolves over time. 
Figure~\ref{fig: real_cpd_graph} displays the graph estimates obtained by thresholding the posterior edge-inclusion probabilities at $0.8$. 
`Manufacturing' remains a prominent component of the estimated dependence structure throughout the three regimes, 
with persistent connections to `Consumer Nondurables' and `Energy'. 
Meanwhile, several other conditional dependencies vary across segments. In particular, the intermediate segment exhibits additional connections involving `Telecommunications', `Health', and `Utilities', whereas the final regime features more pronounced connections involving `Shops', including its links with `Manufacturing', `Energy', and `Consumer Nondurables'. 
These changes suggest a temporal reorganization of cross-industry conditional dependency rather than a uniform strengthening or weakening of all relationships. Our findings are broadly consistent with \cite{10.1214/23-AOAS1801} 
who also identify `Manufacturing' as the principal hub across the three regimes and report an increased role of `Shops' in the post-COVID period. 
Moreover, their estimated graphs exhibit increased connectivity during the initial COVID-19 outbreak, consistent with the emergence of stronger common dependence across industries during this period. 
Although the specific edge configurations differ,  %, partly reflecting the distinct posterior inclusion thresholds employed, 
the two analyses provide complementary evidence of substantial changes in the underlying conditional dependence structure around the COVID-19 pandemic. 
%Importantly, our graph estimates characterize conditional dependency between industry returns after accounting for the remaining portfolios, and should therefore be distinguished from marginal correlations.

Table~\ref{tab:real_data_post_prob_time_step} reports 
posterior probabilities of having a change point at selected time instances. The largest values
occur at $t=61$ and $t=80$, with estimated probabilities of $0.918$
and $0.826$, respectively. The strong support for $t=61$ agrees with
the first change point identified by \cite{10.1214/23-AOAS1801}, 
while the support at $t=80$ is close to their second estimated location at $t=79$. 
These findings are also consistent with the frequentist group-fused graphical lasso (GFGL) results reported by previous works, 
for which $(61,80)$ is recovered under several hyperparameter settings. 
The other listed time points receive much lower  posterior probabilities.
%indicating comparatively weaker support when each time point is considered individually. 
%Taken together,
%the marginal probabilities identify the %principal locations supported
%by the posterior while retaining uncertainty about the precise
%temporal segmentation.

\begin{table}[htbp]
\centering
%\caption{Posterior inference for change points in the real-data
%application to weekly log returns from nine U.S. industry portfolios
%over January 2019--December 2021 ($T=157$, $p=9$).
%For each detected change point, we report its estimated location,
%the marginal posterior probability of a change point at that time,
%and the corresponding 95\% credible interval.}
\begin{tabular}{cccc}
\toprule
Estimated Locations
& Posterior Probability 
& Estimated Locations 
& Posterior Probability \\
\midrule
26 & 0.131 & 87 & 0.094 \\
33 & 0.214 & 96 & 0.052 \\
61 & 0.918 & 99 & 0.082 \\
80 & 0.826 & 105 & 0.104 \\
84 & 0.141 & 115 & 0.108 \\
% Add or remove rows according to the number of detected change points.
\bottomrule
\end{tabular}
\caption{Marginal posterior probabilities of a change point at selected
time points, estimated from weekly log returns of nine U.S. industry
portfolios over January 2019--December 2021 ($T=157$, $p=9$).}
\label{tab:real_data_post_prob_time_step}
\end{table}

%To examine this uncertainty more closely, 
Table~\ref{tab:real_data_cond_post_time_step} reports selected change-point configurations and their posterior probabilities conditionally on the number of change points. 
Among the listed two change-point configurations, $(61,80)$ has the largest
conditional posterior probability, $0.412$, followed by $(61,87)$
with probability $0.215$. 
This result reinforces the evidence for $t=61$ as the first major transition and places substantial conditional support on a second change point near $t=80$. 
For configurations with three change points, $(61,80,98)$ receives the largest listed conditional probability of $0.312$. 
This configuration is particularly noteworthy because $(61,80,98)$ is also among the solutions reported in the GFGL analysis of \cite{10.1214/23-AOAS1801}. 
Their frequentist results show that additional change points can be detected under some hyperparameter settings, illustrating that the inferred segmentation
can depend on the degree of regularization. 
Our conditional posterior summaries similarly allow alternative configurations to be compared while holding the number of change points fixed. 
%The displayed probabilities are conditional on the corresponding number of change points, because the table reports only selected configurations, the probabilities shown for each value of $k$ need not sum to one. 

\begin{table}[htbp]
\centering
%\caption{Posterior inference for change points in the real-data
%application to weekly log returns from nine U.S. industry portfolios
%over January 2019--December 2021 ($T=157$, $p=9$).}
\begin{tabular}{cccc}
\toprule
Number of Est. Change Points
& Estimated Locations 
& Posterior Probability \\
\midrule
2 & (61, 80) & 0.412&\\
2 & (61, 87) & 0.215 &\\
2 & (61, 68) & 0.154 &\\
2 & (68, 85) & 0.121 &\\
3 & (61, 80, 98) & 0.312 &\\
3 & (61, 85, 99) & 0.245 &\\
3 & (56, 80, 103) & 0.121 &\\
3 & (61, 80, 99) & 0.101 &\\
4 & (61, 80, 87, 103) & 0.291 &\\
% Add or remove rows according to the number of detected change points.
\bottomrule
\end{tabular}
\caption{Conditional posterior probabilities of selected change-point
configurations given the number of change points, based on weekly
log returns from nine U.S. industry portfolios over January 2019--December
2021 ($T=157$, $p=9$).}
\label{tab:real_data_cond_post_time_step}
\end{table}

Overall, our real-data analysis yields change-point locations that are in close agreement with  principal transitions identified in previous Bayesian and frequentist analyses, particularly around $t=61$ and $t=80$. 
At the same time, the posterior distribution of the number of change points, the marginal probabilities at individual time points, and the conditional probabilities of complete configurations provide complementary perspectives on uncertainty in the inferred segmentations. 
The computational diagnostics further illustrate the range of configurations explored by the sampler. %although additional diagnostics would be needed to establish convergence and mixing rigorously.
Together, these results demonstrate the practical utility of the proposed method for Bayesian change-point inference in DGGMs. 
%applied to financial data.

% Begin conclusion.tex
\section{Conclusion}
\label{sec: conclusion}
In this paper, we have considered a class of DGGMs and developed a tailored MCMCs framework
for Bayesian change-point inference within this class, with the aim of jointly characterizing temporal
changes in conditional dependence structures and uncertainty in the
location of such changes. 
In contrast to the approach of \cite{10.1214/23-AOAS1801}, our framework jointly models graph structures and segment durations within a single hidden Markov representation and exploits a tailored MCMC method for carrying our statistical inference.
%CSMC with tempered mutation together with a Metropolis-Hastings-based change-point relocation to obtain an MCMC able to efficiently explore the challenging provided joint posterior. 
In more detail, the proposed method incorporates the graph and its
integer-valued duration into a joint latent Markov model state,
allowing graph evolution and change-point waiting times to be
represented and propagated jointly within a particle system. To
facilitate exploration of competing posterior configurations, we
introduce complementary tempered mutation moves that update graph
structures and change-point configurations jointly or separately,
together with a dedicated Metropolis-Hastings mechanism for locally
relocating change points without altering their number. This
combination provides an integrated framework for exploring both
alternative graph structures and competing temporal segmentations.

The numerical experiments demonstrate the potential of the proposed
method for joint inference on change points and evolving graph
structures. In simulated data with graph dimensions ranging from
$p=5$ to $p=20$, the estimated marginal posterior probabilities
successfully identify the true change point, indicating that the
method can recover the principal structural transition across the
considered dimensions. The accompanying  diagnostics provide complementary information on
posterior exploration and the evolution of the inferred conditional dependency
structures. 
%These diagnostics are informative about the behavior of
%the sampler, although further convergence and mixing assessments
%would be needed to establish its computational properties more
%fully.

We have applied the proposed method to weekly logarithmic
returns from nine U.S. industry portfolios over January $2019$-December
$2021$, a period spanning the COVID-19 pandemic. The estimated marginal
posterior probabilities provide strong support for change points at
$t=61$ and $t=80$, broadly agreeing with the principal structural
transitions identified in previous Bayesian and frequentist analyses.
In addition to identifying these prominent locations, the posterior
distribution of the number of change points and the conditional
posterior probabilities of selected configurations characterize
uncertainty across alternative segmentations. In particular, the
results illustrate how marginal change-point probabilities and
configuration-level summaries provide complementary perspectives on
temporal structural uncertainty.

An important computational limitation of the current framework concerns the evaluation of the graph-dependent normalizing constants associated with the $G$-Wishart distribution. 
These constants enter the posterior contributions for alternative graph configurations and generally require Monte Carlo estimation, which can become computationally demanding as the graph dimension increases and a larger number of distinct graph configurations are explored. 
Although the caching strategy adopted in our implementation avoids repeated evaluations for previously encountered graph configurations, the initial estimation of these constants remains a potential computational bottleneck. 
An important direction for future research is therefore the development more efficient approaches to evaluation of such constants, 
e.g., through improved Monte Carlo estimators, variance-reduction techniques, or methods that exploit the structural properties of the underlying graphs. 
More fundamentally, it would be valuable to investigate alternative inferential strategies that circumvent all-together the evaluation of such normalizing constants, 
potentially through auxiliary-variable or exchange-based methods that eliminate unknown normalising constants from the relevant acceptance ratios. 
Such developments could substantially improve the computational scalability of the proposed framework.
In addition, the proposed algorithm offers several opportunities for parallel
computation. In particular, the propagation, weight evaluation, and mutation
steps can be performed independently across particles, while the evaluation
of graph-dependent normalizing constants for distinct graph configurations
can also be parallelised. Further computational gains may be achieved through
parallel MCMC, for example, by running concurrently multiple independent MCMC
chains. These strategies could help extend the proposed
framework to larger graphs and more computationally demanding applications.

Another important research direction is extending the proposed framework beyond GGMs to accommodate more general classes of graphical models, 
including mixed graphical models (see e.g.~\cite{guo:26}) that represent dependencies among heterogeneous continuous and discrete variables. 
Such extensions would broaden the applicability of our framework to complex multivariate data while retaining a unified Bayesian treatment of evolving graph structures and temporal change points.

% Begin ack.tex
\section*{Acknowledgements}
Erdong Guo thanks Pierre Del Moral, Kayvan Sadeghi, Louis Sharrock, Sam Livingstone, Reza Mohammadi, and Kengo Kamatani for helpful discussions. 
Erdong Guo also thanks Nanwei Wang for sharing the PAM$50$ dataset. 
Erdong Guo acknowledges the use of the Myriad High-Performance Computing Facility (Myriad@UCL), 
and the associated support services, in the completion of this work.
% End ack.tex

\clearpage
\bibliography{reference.bib}
\clearpage

\appendix

\section{Conditional SMC with Tempered Mutations: Construction and Justification}
\label{app: tempered_csmc}

This appendix provides further details of the CSMC construction with tempered mutations used in our algorithm. 
In particular, we explain the role of the intermediate states introduced at each time point, how the tempered mutation steps are incorporated into the particle system, and why this construction preserves the original posterior distribution of the latent trajectory.

\subsection{Motivation and construction of the intermediate states.}

In a standard CSMC algorithm, particles are propagated according to the state transition distribution and subsequently reweighted using the corresponding observation potentials. Although this provides a valid particle approximation to the posterior distribution, the resulting particle system may suffer from particle degeneracy, particularly when the observation potentials are highly informative or the state space is complex. To improve the exploration of the local posterior distribution at each time point, we introduce a sequence of intermediate states and use a tempered mutation procedure within the CSMC algorithm.

Recall that the latent state at time $t$ is $X_t=(d_t,G_t)$, and let $P_t(X_t\mid X_{t-1})$ denote its transition distribution. Conditional on the predecessor state $X_{t-1}$, we define a sequence of intermediate target distributions
\[
\pi_{t,\phi}(X_t\mid X_{t-1})
\propto
P_t(X_t\mid X_{t-1})V_t(X_t)^\phi,
\qquad 0\leq\phi\leq1,
\]
where $V_t(X_t)$ is the observation potential at time $t$. At $\phi=0$, the target reduces to the original transition distribution, whereas at $\phi=1$ it coincides with the local posterior distribution,
$\pi_{t,1}(X_t\mid X_{t-1})
\propto
P_t(X_t\mid X_{t-1})V_t(X_t)$.
Thus, tempering provides a gradual transition from the state transition distribution to the local posterior distribution.

For each time point $t$, we introduce a fixed temperature ladder
$
0=\phi_{t,0}<\phi_{t,1}<\cdots<
\phi_{t,L_t}=1$,
and associate with it a sequence of intermediate states
$X_{t,0},X_{t,1},\ldots,X_{t,L_t}$,
Here, $X_{t,0}$ is initially generated from the state transition distribution, while the subsequent states are obtained through a sequence of mutation and reweighting steps. The terminal state $X_{t,L_t}$ is the particle state used in the original latent trajectory. The intermediate states are auxiliary variables introduced to facilitate exploration of the local posterior; they do not change the definition of the original latent state or the posterior distribution of interest.

\subsection{Forward tempered mutation and reweighting.}

Given a predecessor state $X_{t-1,L_{t-1}}$, the initial intermediate state is generated according to
$
X_{t,0}\sim
P_t(\cdot\mid X_{t-1,L_{t-1}})
$.
At each subsequent tempering level $\ell=1,\ldots,L_t$, we first apply two Metropolis--Hastings mutation kernels sequentially. Specifically, starting from $X_{t,\ell-1}$, we first apply the change-point configuration mutation kernel $K_{\mathrm{cp}}$, followed by the graph-only mutation kernel $K_{\mathrm{graph}}$. Both kernels target the preceding-temperature distribution
$
\pi_{t,\phi_{t,\ell-1}}
(\cdot\mid X_{t-1,L_{t-1}})
$.
We denote their composition by
$
K_{t,\ell}
(\mathrm{d}X_{t,\ell}\mid X_{t,\ell-1},
X_{t-1,L_{t-1}})
$.
Consequently, the forward mutation step can be represented as
$
X_{t,\ell}\sim
K_{t,\ell}(\cdot\mid X_{t,\ell-1},
X_{t-1,L_{t-1}})
$.

The two mutation kernels are designed to be individually invariant with respect to the same preceding-temperature target. Their composition is therefore also invariant with respect to this target, although it is not generally reversible. The fixed order of the two mutations is maintained at every tempering level.

After mutation, the particle is assigned the incremental importance weight
$
w_{t,\ell}
=
V_t(X_{t,\ell})^{
\phi_{t,\ell}-\phi_{t,\ell-1}}
$.
This weighting step moves the particle distribution from the preceding-temperature target towards the next-temperature target. In particular, if the particles before mutation are distributed according to $\pi_{t,\phi_{t,\ell-1}}$, invariance of $K_{t,\ell}$ ensures that their distribution remains unchanged by mutation. Reweighting by the above incremental potential then gives
\[
\pi_{t,\phi_{t,\ell-1}}(X_t\mid X_{t-1})
V_t(X_t)^{\phi_{t,\ell}-\phi_{t,\ell-1}}
\propto
\pi_{t,\phi_{t,\ell}}(X_t\mid X_{t-1}).
\]
Thus, the combination of mutation and incremental weighting provides a sequence of transitions between the intermediate target distributions, ultimately recovering the desired local posterior at $\phi_{t,L_t}=1$.

In the particle implementation, the incremental weights are normalized and used to resample the particles before proceeding to the next tempering level. This gives a mutate--weight--resample procedure at each level. The mutation step improves exploration of the current tempered target, while the incremental weighting step incorporates the additional contribution of the observation potential. Resampling then concentrates computational effort on particles with relatively high importance weights.

\subsection{Why the intermediate states preserve the original target.}

The introduction of intermediate states and mutation kernels does not alter the posterior distribution targeted by the CSMC algorithm. To see this, consider the extended sequence of states at a fixed time point $t$, conditional on its predecessor state. Ignoring normalizing constants, its joint distribution is constructed as
\[
\begin{aligned}
 P_t(\mathrm{d}X_{t,0}\mid X_{t-1,L_{t-1}})
\times
\prod_{\ell=1}^{L_t}
K_{t,\ell}(\mathrm{d}X_{t,\ell}
\mid X_{t,\ell-1},X_{t-1,L_{t-1}})
V_t(X_{t,\ell})^{
\phi_{t,\ell}-\phi_{t,\ell-1}}.
\end{aligned}
\]
The key property is that each mutation kernel $K_{t,\ell}$ leaves the preceding-temperature target invariant. Starting from the transition distribution at $\phi_{t,0}=0$, each successive mutation and reweighting step therefore produces the next tempered target. Integrating out the intermediate states consequently leaves the terminal marginal distribution proportional to
$
P_t(X_{t,L_t}\mid X_{t-1,L_{t-1}})
V_t(X_{t,L_t})
$,
which is precisely the original local posterior contribution.

Applying this construction sequentially over $t=1,\ldots,T$ gives the original joint posterior distribution of the terminal states,
\[
p(X_{1:T}\mid Y_{1:T})
\propto
\mu(X_1)
\prod_{t=2}^{T}P_t(X_t\mid X_{t-1})
\prod_{t=1}^{T}V_t(X_t),
\]
where $\mu$ denotes the initial distribution of $X_1$. Hence, the intermediate states serve only to construct a more effective particle transition mechanism; after they are integrated out, the target distribution remains unchanged.

\subsection{Conditional reference trajectory and backward simulation.}

In the CSMC algorithm, a reference trajectory
$
X_{1:T}^{\mathrm{ref}}
=
(X_1^{\mathrm{ref}},\ldots,X_T^{\mathrm{ref}})
$
is retained from the preceding MCMC iteration. To incorporate this trajectory into the extended particle system, it must be augmented with the corresponding intermediate states
\[
X_{t,0:L_t}^{\mathrm{ref}}
=
(X_{t,0}^{\mathrm{ref}},\ldots,
X_{t,L_t}^{\mathrm{ref}}),
\qquad
X_{t,L_t}^{\mathrm{ref}}=X_t^{\mathrm{ref}}.
\]
These intermediate reference states are generated backwards, conditional on the reference trajectory.

For this purpose, we use the reverse of the forward composite mutation kernel. Since the forward mutation applies $K_{\mathrm{cp}}$ followed by $K_{\mathrm{graph}}$, and both component kernels are reversible with respect to the same preceding-temperature target, the reverse mutation applies $K_{\mathrm{graph}}$ first and then $K_{\mathrm{cp}}$. More explicitly, for $\ell=L_t,\ldots,1$, we generate
\[
\begin{aligned}
&Y_{t,\ell}^{\mathrm{ref}}
\sim
K_{\mathrm{graph}}\big(
\cdot\mid X_{t,\ell}^{\mathrm{ref}},
X_{t-1}^{\mathrm{ref}}\big),\\
&X_{t,\ell-1}^{\mathrm{ref}}
\sim
K_{\mathrm{cp}}\big(
\cdot\mid Y_{t,\ell}^{\mathrm{ref}},
X_{t-1}^{\mathrm{ref}}\big).
\end{aligned}
\]
Here, $X_{t-1}^{\mathrm{ref}}$ denotes the reference predecessor state, with the appropriate initial-state convention at $t=1$. The auxiliary state $Y_{t,\ell}^{\mathrm{ref}}$ is introduced only to express the reverse-order application of the two mutation kernels and is not itself an additional state in the original latent trajectory.

It is important that the backward simulation uses the complete Metropolis--Hastings kernels, including their rejection self-loops, rather than merely reversing the proposal mechanisms. This ensures that the intermediate reference states are generated according to the appropriate backward conditional distribution associated with the extended construction. In particular, the backward simulation is not obtained by applying the two forward mutation kernels in their original order.

\subsection{Conditional SMC with tempered mutations.}

Having constructed the intermediate reference states, we can perform the conditional SMC update. At each time point $t$, the non-reference particles are initially propagated according to
$
X_{t,0}^{(i)}
\sim
P_t\big(
\cdot\mid
X_{t-1,L_{t-1}}^{a_t^{(i)}}
\big)
$,
where $a_t^{(i)}$ denotes the index of the predecessor particle associated with particle $i$. At $t=1$, propagation is instead performed from the initial distribution $\mu$. The reference particle is initialized at $X_{t,0}^{\mathrm{ref}}$.

At each tempering level $\ell$, the non-reference particles undergo the two sequential MH mutations, first $K_{\mathrm{cp}}$ and then $K_{\mathrm{graph}}$, targeting the preceding-temperature distribution conditional on their respective predecessor states. The reference particle is not independently mutated in this forward pass; instead, it is fixed at the corresponding backward-simulated state,
$
X_{t,\ell}^{(N)}
=
X_{t,\ell}^{\mathrm{ref}}
$.
The incremental importance weights are then calculated as
$
w_{t,\ell}^{(i)}
=
V_t(X_{t,\ell}^{(i)})^{
\phi_{t,\ell}-\phi_{t,\ell-1}},
\quad i=1,\ldots,N
$.
Conditional resampling is performed using the normalized weights. The ancestor index of the reference particle is constrained to remain $N$, while the other particles are resampled according to the categorical distribution defined by the normalized incremental weights. The particle states and their associated predecessor indices are carried forward together, ensuring that every particle remains associated with the correct predecessor state throughout the tempering procedure.

After completing all $L_t$ tempering levels, the resulting particle population approximates the local posterior distribution at time $t$. The terminal particle population is then used to initialize the particle system at the next time point. Since resampling is performed at the final tempering level as well, the terminal particle weights are uniform. A terminal particle is therefore selected uniformly, and its genealogy is traced backwards through the predecessor indices to obtain a complete trajectory
$
X_{1:T}^{\star}
=
(X_1^{\star},\ldots,X_T^{\star})
$.
This trajectory constitutes the new CSMC draw before the additional change-point relocation step described in the main text.

Finally, the Metropolis--Hastings relocation move is applied to $X_{1:T}^{\star}$ and targets the original posterior distribution $p(X_{1:T}\mid Y_{1:T})$. The resulting trajectory is used as the reference trajectory in the next MCMC iteration. No temperature-dependent correction is required in this relocation step, since the intermediate tempered states are auxiliary variables and the relocation kernel acts directly on the original latent trajectory.

Overall, the proposed construction introduces intermediate states to facilitate gradual exploration of the local posterior distribution, while preserving the original posterior target through invariant mutation kernels, incremental importance weighting, and conditional resampling. The backward augmentation of the reference trajectory ensures that the conditional particle system is compatible with the same extended construction. Consequently, the resulting CSMC update, together with the subsequent change-point relocation step, preserves the desired posterior distribution.

\section{Additional Experimental Results and Settings}
\label{app: simu_data_results}

\subsection{Further Experiments with Synthetic Data}
We investigate the performance of the proposed MCMC algorithm in 
more complex simulation settings involving multiple change points. 
We consider piecewise-constant GGMs in which the underlying conditional dependence 
structure changes abruptly at a finite number of time points. 
In contrast to the single change-point experiments presented in 
Section~\ref{subsec: simulation}, which consider a time series 
of length $T=100$ with a true change point at $t=50$, the 
additional experiments examine scenarios with two and four 
change points, thereby providing further assessment of the 
algorithm under increasingly complex temporal segmentation.

Specifically, we consider graph dimensions $p\in\{10,20\}$ and 
two multiple change-point configurations, corresponding to 
$\kappa=2$ and $\kappa=4$, respectively. For each configuration, 
the observation horizon is set to $T=200$, and the 
true change-point locations are specified as 
$\mathcal{C}^{\star}_{2}=\{67, 134\}$ 
and 
$\mathcal{C}^{\star}_{4}=\{40, 80, 120, 160\}$, respectively. 
%The underlying graphical structures are held constant within 
%each temporal regime and change at the corresponding 
%change points. The graph structures and associated precision 
%matrices are generated according to 
%For each segment, the precision matrix is sampled from a G-Wishart distribution with degrees of freedom \(b=3\) and a diagonal scale matrix, which facilitates the generation of graphical structures with controlled sparsity while maintaining positive definiteness. 
%The remaining simulation parameters, including the initial graph edge probability \(p_{\mathrm{init}}=0.2\), the graph transition probability \(p_g=0.6\), are kept fixed across the corresponding experiments to facilitate comparisons between graph dimensions and change-point configurations.
For each temporal regime, we generate the underlying graph and its associated precision matrix according to the following procedure. The graph structure is initialized according to an edge-inclusion probability of $p_{\mathrm{init}}=0.2$, while the graph transition mechanism across successive regimes is governed by the transition probability $p_g=0.6$. 
Conditional on the graph structure in each regime, the corresponding precision matrix is sampled from a $G$-Wishart distribution with degrees of freedom $\delta=3$ and identity scale matrix. 
This construction ensures that the generated precision matrices are positive definite and compatible with the conditional independence constraints encoded by their associated graphs. 
The resulting precision matrix is held fixed within each regime and changes at the prescribed change points. 
Given the regime-specific precision matrix $K_r$, the observations within regime $r$ are independently generated from the Gaussian distribution $Y_t\mid K_r\sim \mathcal{N}_p(0, K_r^{-1})$,
for all time points belonging to that regime. The remaining data-generating parameters are held fixed across the corresponding experiments to facilitate comparisons across graph dimensions and change-point configurations.

For the numerical experiments, our algorithm is implemented using $N=200$ particles. 
The tempering procedure is controlled by an ESS threshold of $\tau_{\mathrm{ESS}}=0.8$, 
%corresponding to $80\%$ of the particle population $(\mathrm{ESS}_{\mathrm{thr}}/N_{\mathrm{part}}=0.8)$, 
with the intermediate tempering levels determined according to an adaptive tempering scheme, as illustrated in Section~\ref{subsec:tempering_and_resample}. 
At each tempering level, we perform $R=10$ mutation steps. 
The algorithm is run for $I=10{,}000$ MCMC iterations. 
All algorithmic settings are kept fixed across the simulation configurations.

\begin{figure}[!htbp]
\centering
\includegraphics[width=1\linewidth]{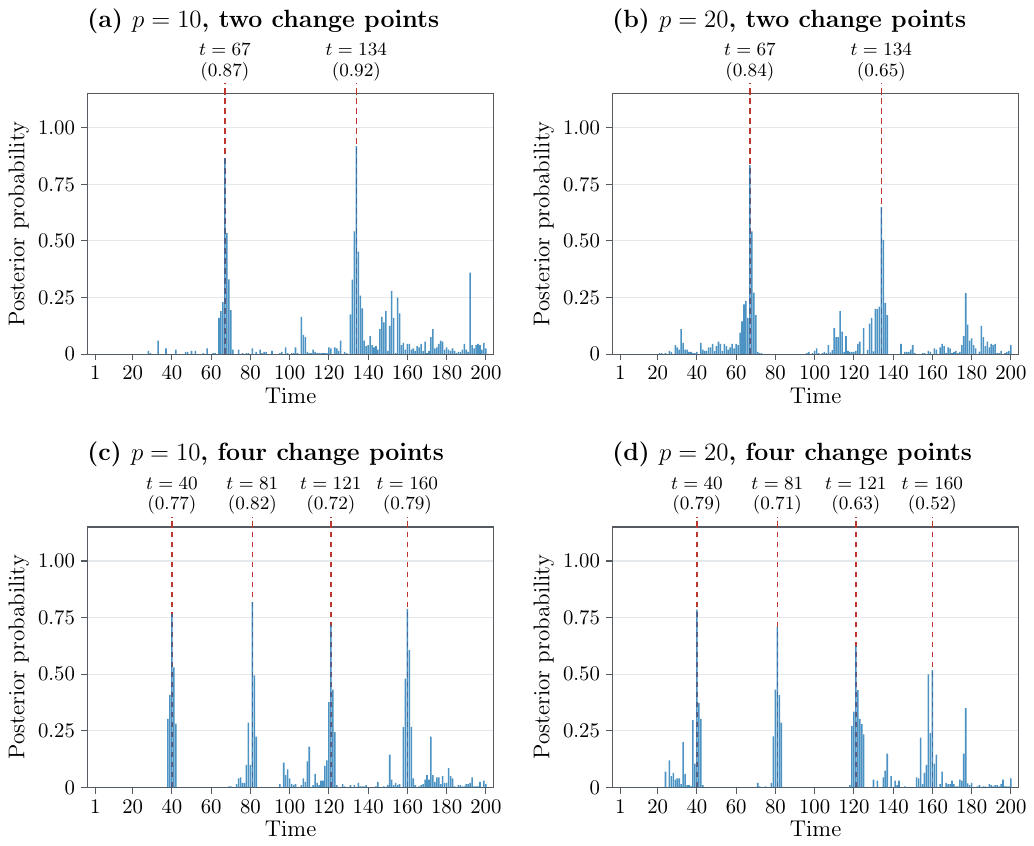}
\caption{Marginal posterior change-point probabilities in the
multiple change-point simulation experiments. The first row
corresponds to the two change-point configurations with
$p=10$ and $p=20$, from left to right, respectively.
The second row presents the corresponding results for the
four change-point configurations.}
\label{fig: simu_cpd_multi}
\end{figure}

Figure~\ref{fig: simu_cpd_multi} presents the marginal posterior probabilities of individual time points being change points for the four experimental configurations. Across all four settings, the posterior probability profiles successfully identify the true change-point locations, exhibiting pronounced peaks at the corresponding locations or within one to two time steps from them. In particular, the posterior probabilities attain their highest values around all true change points, indicating that the proposed algorithm accurately localizes multiple structural transitions even when the number of change points increases from two to four and the graph dimension increases from $p=10$ to $p=20$. These results provide further evidence of the effectiveness of the proposed algorithm in recovering multiple change points in DGGMs.

\subsection{Further Details about the Real Data}
For the real-data application, we consider the weekly logarithmic returns of nine U.S. industry portfolios over the period from January 2019 to December 2021. 
The daily portfolio returns are obtained from Kenneth R. French's Data Library, and the corresponding weekly logarithmic returns are constructed to form a multivariate time series with \(p=9\) variables and \(T=157\) observations. 
The nine portfolios represent Consumer Nondurables (NoDur), Consumer Durables (Durbl), Manufacturing (Manuf), Energy (Enrgy), Business Equipment (HiTec), Telecommunications (Telcm), Shops (Shops), Health (Hlth), and Utilities (Utils). 
The resulting weekly logarithmic return series are standardized prior to model fitting. 
This dataset provides a real-world setting for investigating temporal changes in the conditional dependence structure among industry portfolios over a period encompassing the COVID-19 pandemic.

For posterior inference, we adopt the same algorithmic settings as in the synthetic experiments, including the particle population, ESS threshold, adaptive tempering procedure, mutation steps, and total number of iterations. 

\section{Computational Times}
\label{app: computational_complexity}
\begin{figure}[!htbp]
\centering
\begin{subfigure}{.48\textwidth}
\centering
\includegraphics[width=0.9\linewidth]{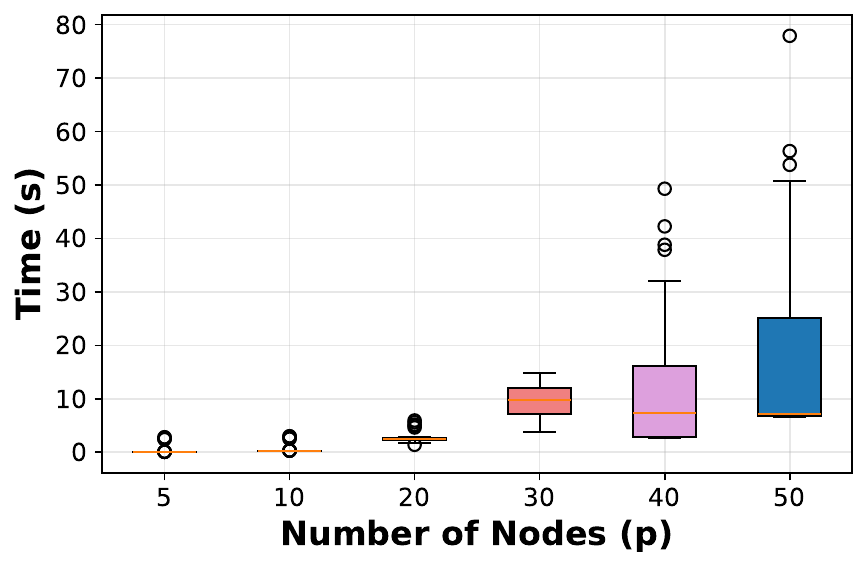}
\caption{Per-iteration time (cached).}
\label{fig:timing_total}
\end{subfigure}
\begin{subfigure}{.48\textwidth}
\centering
\includegraphics[width=0.9\linewidth]{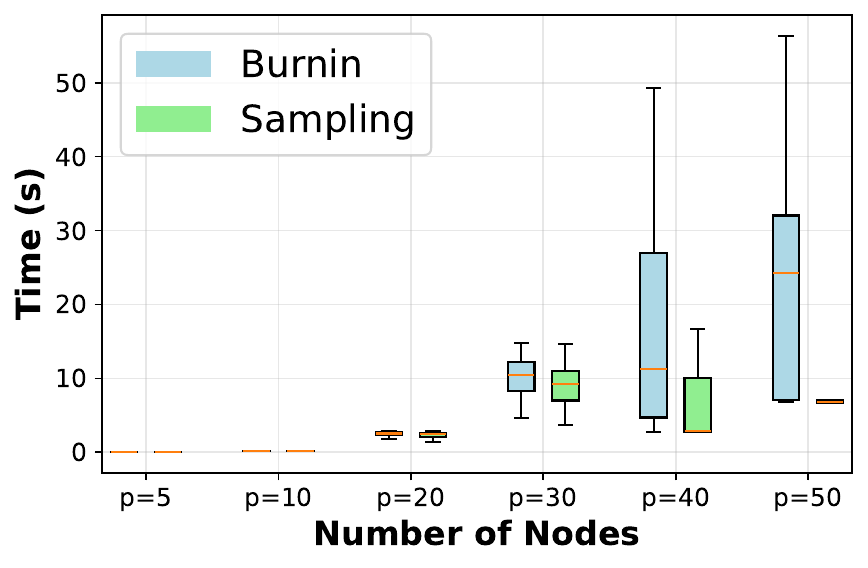}
\caption{Phase-wise time (cached).}
\label{fig:timing_phase}
\end{subfigure} \\[2mm]
\begin{subfigure}{.48\textwidth}
\centering
\includegraphics[width=0.9\linewidth]{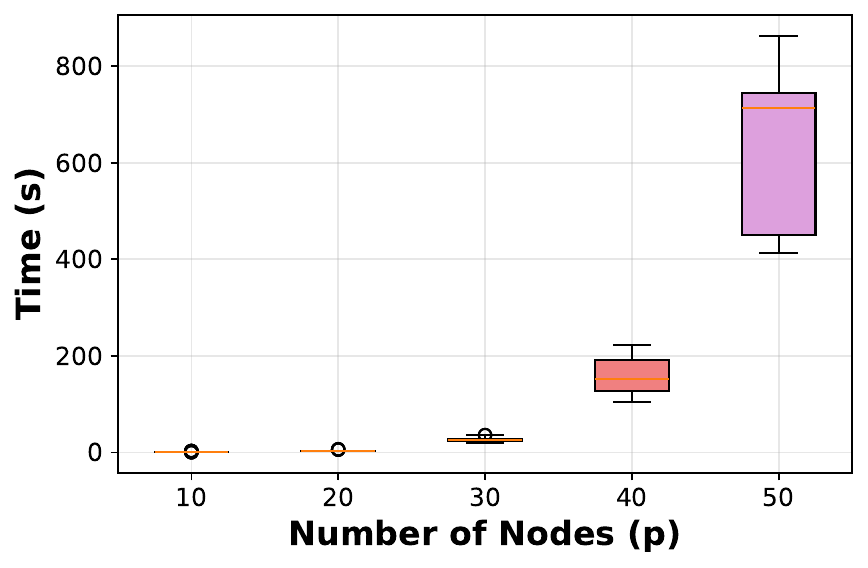}
\caption{Per-iteration time (uncached).}
\label{fig:timing_total_nocache}
\end{subfigure}
\begin{subfigure}{.48\textwidth}
\centering
\includegraphics[width=0.9\linewidth]{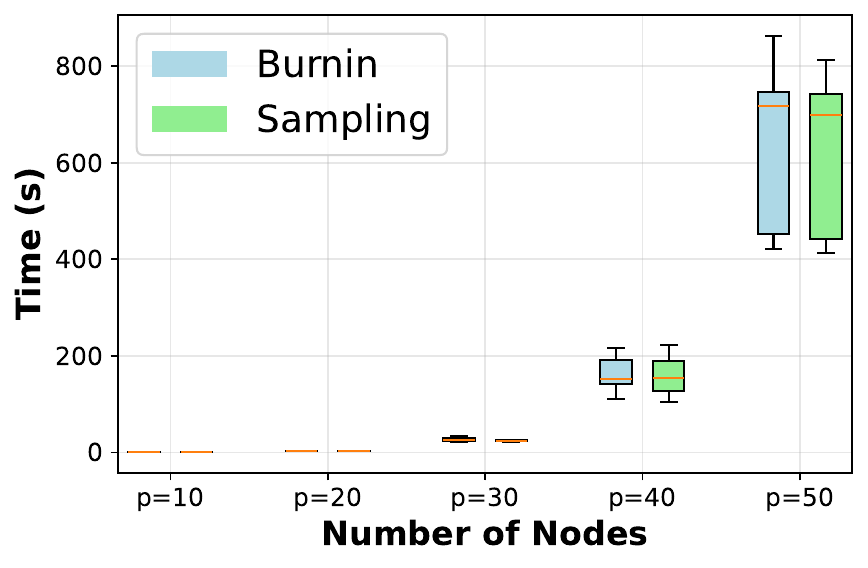}
\caption{Phase-wise time (uncached).}
\label{fig:timing_phase_nocache}
\end{subfigure}
\caption{Computational efficiency of the proposed algorithm as the number of graph nodes increases from $p=10$ to $p=50$, with and without caching-based acceleration. The first row reports computational times with caching, whereas the second row presents the corresponding results without caching. The left panels show the per-iteration computational time, and the right panels separately report the computational times for burn-in and posterior sampling. All boxplots are based on ten independent experimental repetitions.}
\label{fig:computational_complexity}
\end{figure}

We investigate the computational efficiency of the proposed algorithm by comparing implementations with and without caching of the $G$-Wishart normalising constants. 
Figure~\ref{fig:computational_complexity} reports the computational times as the graph dimension increases from $p=10$ to $p=50$, with results summarized using boxplots from ten independent experimental repetitions. The first row presents the computational times obtained with caching, whereas the second row reports the corresponding results without caching. The left panels display the average computational time per iteration, and the right panels separately report the computational costs associated with burn-in and posterior sampling.

The computational savings achieved by caching become increasingly pronounced as the graph dimension increases. In particular, the mean computational time per MCMC iteration decreases from approximately $159.55$ seconds to $11.64$ seconds at $p=40$, corresponding to a speedup of approximately $13.7$ times. At $p=50$, the computational time decreases from approximately $626.81$ seconds to $18.11$ seconds, yielding a speedup of approximately $34.6$ times. In contrast, the computational costs of the two implementations are comparable at $p=10$, where caching provides essentially no improvement. These results indicate that caching becomes particularly advantageous in higher-dimensional settings, where the computational cost of evaluating graph-dependent increases substantially.

The observed acceleration is primarily attributable to the reference-mutation phase. At $p=50$, caching reduces the mean computational time associated with reference mutations from approximately $625.55$ seconds to $17.13$ seconds, corresponding to a speedup of approximately $36.5$ times. By comparison, the computational time associated with the particle-filter phase decreases from approximately $1.26$ seconds to $0.98$ seconds. This relatively modest reduction indicates that the principal computational bottleneck in the uncached implementation lies in the graph-dependent calculations performed during the mutation steps, rather than in particle propagation itself.

The effectiveness of caching is particularly noteworthy given the combinatorial size of the graph space. For an undirected graph on $p$ nodes without self-loops, the number of possible graph configurations is $2^{p(p-1)/2}$, which grows super-exponentially with $p$. Nevertheless, the computational benefit of caching does not require the entire graph space to be explored or stored. During a finite run of the particle-based algorithm, particles typically encounter only a subset of all possible graph configurations, and graph structures may be revisited across particles and iterations. By storing the $G$-Wishart normalising constant estimate once it has been evaluated for a particular graph, subsequent evaluations involving the same graph can reuse the stored value, avoiding a repeated expensive computation. Clearly, the practical effectiveness of caching depends on the number of distinct graph configurations encountered and the frequency with which previously encountered configurations are revisited, rather than on the cardinality of the entire graph space.

%Importantly, caching constitutes an exact computational optimization and does not modify the target posterior distribution or the transition and resampling mechanisms of the underlying particle algorithm. Provided that cached normalising constants are evaluated accurately and retrieved consistently for their corresponding graph configurations, the cached and uncached implementations are statistically equivalent. In particular, caching does not introduce additional particle degeneracy, although it does not eliminate the possibility of particle degeneracy inherent in SMC methods. Overall, these results demonstrate that caching provides a highly effective means of reducing computational costs in higher-dimensional DGGMs while preserving the statistical validity of the proposed inference procedure.

\end{document}